\documentclass[%
aps,prd,
reprint,
preprintnumbers,
showkeys,superscriptaddress,
floatfix,
nofootinbib,nobibnotes
]{revtex4-2}

\usepackage{graphicx}
\usepackage{mathtools,amssymb,physics} 				    
\usepackage{booktabs,multirow}                          
\usepackage{hyperref}                                   
\usepackage[capitalise]{cleveref}				        
\usepackage{orcidlink}						            

\crefname{section}{Sec.}{Secs.}
\Crefname{section}{Section}{Sections}
\graphicspath{{./figs/}}
\hypersetup{
colorlinks=true, urlcolor=blue, citecolor=blue, linkcolor=blue,
pdfauthor={Kento Asai, Shohei Okawa, Riasat Sheikh},
pdftitle={Paleo-detector sensitivities to electromagnetic form factors of dark matter}
}

\begin{document}
\title{Paleo-detector sensitivities to electromagnetic form factors of dark matter}

\author{Kento Asai\,\orcidlink{0000-0002-6050-4097}}
\email{kento.asai@yukawa.kyoto-u.ac.jp}
\affiliation{Yukawa Institute for Theoretical Physics, Kyoto University, \\ Kyoto 606-8502 Japan}

\author{Shohei Okawa\,\orcidlink{0000-0002-6454-4539}}
\email{shohei.okawa@apctp.org}
\affiliation{Asia Pacific Center for Theoretical Physics, \\ Pohang, 37673, Korea}
\affiliation{Department of Physics, Pohang University of Science and Technology, \\ Pohang, 37673, Korea}
\affiliation{Department of Physics, Kyushu University,  \\ 744 Motooka, Nishi-ku, Fukuoka, 819-0395, Japan}

\author{Riasat Sheikh\,\orcidlink{0009-0007-1207-1358}}
\email[Corresponding author: ]{riasat.sheikh@phys.kyushu-u.ac.jp}
\affiliation{Department of Physics, Kyushu University,  \\ 744 Motooka, Nishi-ku, Fukuoka, 819-0395, Japan}

\date{\today}

\begin{abstract}
    Paleo-detectors, ancient minerals that record nuclear recoils as damage
    tracks over geological timescales, offer
    an alternative approach to
    searching for dark matter (DM), particularly in the light mass regime,
    where conventional direct
    detection experiments lose sensitivity.
    We study their reach for the electromagnetic form factors of DM, namely
    the charge radius, the magnetic and electric dipole moments, and the
    anapole moment, each of which produces a distinct nuclear-recoil
    spectrum. We compute the track-length spectra in olivine with track responses
    simulated for each recoiling nucleus and derive projected limits in the
    presence of neutrino and radiogenic backgrounds. A $100~{\rm g}$,
    billion-year-old sample read out with $10~{\rm nm}$ resolution, or a
    $10~{\rm mg}$ sample with $1~{\rm nm}$ resolution, improves
    on current direct-detection limits on all four form factors for DM masses
    below $6$--$9~{\rm GeV}$, by up to an order of magnitude
    in the coupling at a few GeV. Reading out $100~{\rm g}$
    with $1~{\rm nm}$ resolution would extend this to $9$--$15~{\rm GeV}$ with an improvement of about two orders of magnitude.
    In a muon-portal model with a light neutral scalar, where the charge radius,
    magnetic dipole and anapole arise at one loop, paleo-detectors can test
    thermal Dirac DM at a few GeV in a region allowed by direct-detection and
    cosmic microwave background constraints.
\end{abstract}

\preprint{YITP-26-172}
\preprint{KYUSHU-HET-389}

\maketitle

\section{Introduction}
\label{sec:intro}

Astrophysical and cosmological observations indicate that most of the
matter in the Universe consists of a non-luminous component, known as dark
matter (DM)~\cite{Bertone:2004pz, Planck:2018vyg}, yet its nature remains
elusive. A well-studied candidate is a particle with weak couplings to the
Standard Model (SM) whose abundance is set by thermal freeze-out.
direct-detection experiments search for such particles through the nuclear
recoils they induce in underground detectors. Liquid xenon-based
experiments, however, have found no affirmative DM signal so far and set
the strongest limits on spin-independent nuclear scattering for DM masses
greater than about $10\,{\rm GeV}$~\cite{LZ:2024zvo, XENON:2025vwd,
PandaX:2024qfu}. For lighter DM, their sensitivity falls off because the
recoil energies approach the detection threshold.

Paleo-detection, which searches for DM using ancient
minerals~\cite{Snowden-Ifft:1995zgn}, has recently seen renewed
interest~\cite{Baum:2018tfw, Drukier:2018pdy, Baum:2021jak, Baum:2023cct}.
Instead of a large target mass, it uses small yet old samples and counts
the permanent damage tracks left by nuclear recoils. A major advantage of
this approach is the immense age of minerals, albeit at the cost of losing
real-time detection capability. For a one-gram sample with an age of one
billion years, the exposure, the product of target mass and time,
corresponds to one kiloton-year, which is a few orders of magnitude larger
than that of the current leading direct-detection experiments. This large
exposure, together with nanometer-scale readout of the short tracks left
by light nuclei, makes paleo-detectors competitive with these experiments,
in particular for light DM~\cite{Baum:2018tfw, Drukier:2018pdy,
Baum:2021jak, Fung:2025cub}.

Although DM must be electrically neutral to a good approximation, it can
still couple to photons through non-vanishing electromagnetic form
factors, such as magnetic and electric dipoles~\cite{Pospelov:2000bq,
Sigurdson:2004zp, Masso:2009mu, Barger:2010gv, Fitzpatrick:2010br,
Banks:2010eh}, or through a tiny electric charge~\cite{Holdom:1985ag,
Goldberg:1986nk}. Indeed, DM interacts with ordinary matter mainly through
these form factors in some models~\cite{Ibarra:2015fqa, Kawamura:2020qxo}.
DM with electromagnetic form factors has been constrained directly through
nuclear and electron recoils at underground
laboratories~\cite{Pospelov:2000bq, Sigurdson:2004zp, Masso:2009mu,
Barger:2010gv, Fitzpatrick:2010br, Banks:2010eh, DelNobile:2014eta,
Kang:2018oej, Hisano:2020qkq, Hambye:2021xvd, Bose:2023yll,
Ibarra:2024mpq}, through measurements of rare meson
decays~\cite{Sigurdson:2004zp} and at collider and fixed-target
experiments~\cite{Fortin:2011hv, Chu:2018qrm, Zhang:2022ijx}, as well as
indirectly through electroweak precision tests~\cite{Sigurdson:2004zp},
stellar cooling~\cite{Chu:2018qrm, Chu:2019rok} and heating of celestial
bodies~\cite{Ibarra:2026otc}.

Paleo-detector projections exist for canonical spin-independent and
spin-dependent scattering~\cite{Baum:2018tfw, Drukier:2018pdy,
Baum:2021jak, Fung:2025cub} and, more recently, for the full set of
non-relativistic effective operators with isoscalar contact
couplings~\cite{Theodosopoulos:2026ehn}. None of these projections
includes the electromagnetic form factors of DM. The form factors couple
DM to the protons of the nucleus through photon exchange, and the dipole
cross sections grow toward low recoil energies, so neither feature is
captured by contact couplings that treat protons and neutrons alike.

In this paper, we compute the sensitivity of paleo-detectors to the
electromagnetic form factors of DM, namely the charge radius, the magnetic
and electric dipole moments, and the anapole moment. These form factors
induce nuclear recoils with different dependence on the recoil energy and
the DM velocity, and hence different track-length spectra. We fold each
recoil spectrum with the olivine track response, simulated nucleus by
nucleus with the Monte Carlo code \texttt{TRIM} (Transport of Ions in
Matter) of the \texttt{SRIM} (Stopping and Range of Ions in Matter)
package~\cite{Ziegler:2010bzy}. Using a binned likelihood that includes
neutrino and radiogenic backgrounds, we derive projected limits and
compare them with current direct-detection limits recast to the same
couplings. Finally, we connect these limits to a thermal DM model. We
compute the form factors induced at one loop in a lepton-portal model, in
which photon- and $Z$-exchange diagrams interfere in a target-dependent
way, and determine where paleo-detectors probe the thermal relic target.

The paper is organized as follows. In \cref{sec:dm-em}, we introduce the
effective interactions, recoil kinematics, and scattering cross sections.
In \cref{sec:paleo-detection}, we specify the mineral configurations,
track response, backgrounds, and statistical analysis. The signal spectra
and projected sensitivities are presented in \cref{sec:sensitivity},
followed by the lepton-portal application in \cref{sec:UVmodel}. We
conclude in \cref{sec:summary}. In the appendices, we give the details of
our analysis. In \Cref{app:track-response}, we describe the SRIM
simulation of the track response and the reconstruction of track lengths
from the collision sites. In \Cref{app:portal-matching}, we give the loop
functions and annihilation rates of the lepton-portal model, and in
\Cref{app:lz-recast}, explain how the direct-detection limits are recast
to the electromagnetic couplings and to the lepton-portal model.


\section{Electromagnetic interactions and nuclear recoils}
\label{sec:dm-em}

We consider a Dirac fermion $\chi$, stabilized by a global ${\rm
U}(1)_\chi$ symmetry, that interacts with photons via the effective
operators,
\begin{equation}
    \begin{split}
        \MoveEqLeft[4]
        \mathcal{L}_\chi = \bar{\chi} \qty(i\gamma^\mu \partial_\mu - m_\chi^{}) \chi
        + b_\chi\, \bar{\chi} \gamma_\mu^{} \chi\, \partial_\nu F^{\mu\nu}                   \\
         & + \frac{\mu_\chi^{}}{2}\, \bar{\chi} \sigma_{\mu\nu}^{} \chi\, F^{\mu\nu}
        + i \frac{d_\chi}{2}\, \bar{\chi} \sigma_{\mu\nu}^{} \gamma_5^{} \chi\, F^{\mu\nu}   \\
         & + a_\chi^{}\, \bar{\chi} \gamma_\mu^{} \gamma_5^{} \chi\, \partial_\nu F^{\mu\nu}
    \end{split}
    \label{eq:Lint_Dirac}
\end{equation}
with $\sigma_{\mu\nu}^{} = i\comm{\gamma_\mu^{}}{\gamma_\nu^{}}/2$.
Here, $b_\chi$, $\mu_\chi^{}$, $d_\chi$, and $a_\chi^{}$ are the charge
radius, magnetic dipole moment, electric dipole moment, and anapole
moment, respectively~\cite{Pospelov:2000bq, Sigurdson:2004zp, Ho:2012bg}. In many models,
these interactions arise at one loop from DM couplings to a charged SM
fermion and a charged mediator~\cite{Ibarra:2015fqa, Kawamura:2020qxo}.

The operators in \cref{eq:Lint_Dirac} induce elastic DM--nucleus
scattering. We neglect spin-dependent contributions, which are small in
olivine, whose main isotopes with nonzero spin ($^{25}{\rm Mg}$,
$^{29}{\rm Si}$, $^{57}{\rm Fe}$) have natural abundances $\lesssim 10\%$.
The spin-independent differential cross section~\cite{Ibarra:2015fqa,
Kawamura:2020qxo} is
\begin{equation}
    \begin{split}
        \MoveEqLeft[4]
        \dv{\sigma_T^{}}{E_R}
        = \frac{\alpha Z_T^2}{v_{\rm DM}^2}\,
        \abs{F\qty(E_R)}^2 \,\Theta\qty(v_{\rm DM}^{} - v_{\rm DM}^{\rm min})
        \\
         & \times\Biggl\{
        2m_T^{} \qty(b_\chi + \frac{\mu_\chi^{}}{2m_\chi^{}})^2
        \\
         & \qquad + \qty(2m_T^{} a_\chi^2 + \frac{\mu_\chi^2}{E_R})
        \qty[v_{\rm DM}^2 - \qty(v_{\rm DM}^{\rm min})^2]
        \\
         & \qquad + d_\chi^2 \qty(\frac{1}{E_R} - \frac{1}{m_\chi^{}})
        \Biggr\}\,.
    \end{split}
    \label{eq:diff_xsec}
\end{equation}
In \cref{eq:diff_xsec}, $\alpha$ is the fine-structure constant, $Z_T$ and
$m_T^{}$ are the atomic number and the mass of the target nucleus $T$, respectively, $F(E_R)$
is the Helm form factor~\cite{Helm:1956zz,Lewin:1995rx}, $\Theta$ is the Heaviside step function,
$v_{\rm DM}^{} = \abs{\vec{v}_{\rm DM}}$ is the DM speed in the Earth frame,
$v_{\rm DM}^{\rm min} = \sqrt{\mathstrut m_T^{} E_R/(2\mu_T^2)}$ is the minimum speed
required to produce a nuclear recoil energy $E_R$, and
$\mu_T = m_\chi^{} m_T^{}/(m_\chi^{} + m_T^{})$ is the DM--nucleus reduced
mass.

The differential recoil rate per unit mass of target species $T$ is
obtained by averaging the cross section over the incoming DM flux,
\begin{equation}
    \dv{R_T}{E_R}
    = \frac{\rho_{\rm DM}^{}}{m_\chi^{} m_T^{}}
    \int_0^{v_{\rm DM}^{\rm max}}\dd v_{\rm DM}^{}\,v_{\rm DM}^{}\,f_v(v_{\rm DM}^{})\;
    \dv{\sigma_T^{}}{E_R} \,,
    \label{eq:dRdER}
\end{equation}
where $\rho_{\rm DM}^{} = 0.3~{\rm GeV\,cm^{-3}}$ is the local DM mass
density, and $f_v(v_{\rm DM}^{})$ is the DM speed distribution. We adopt the
standard halo model, an isotropic Maxwell--Boltzmann distribution in the
Galactic rest frame with most probable speed $v_0^{} = 220~{\rm
        km\,s^{-1}}$, truncated at the escape speed $v_{\rm esc}^{} \simeq 544~{\rm
        km\,s^{-1}}$. We take the Earth's speed relative to the Galactic rest frame
to be the solar-system speed, $v_E^{} \simeq 242~{\rm km\,s^{-1}}$, since
the annual modulation from the Earth's orbit averages out over the
exposure.
Boosting to the Earth frame and integrating over the DM directions gives
\begin{equation}
    \begin{gathered}
        f_v(v_{\rm DM}^{}) = \frac{v_{\rm DM}^{}}{v_E^{}}
        \qty\Big[\tilde{f}\qty(v_{\rm DM}^{} - v_E^{}) - \tilde{f}\qty(v_{\rm DM}^{} + v_E^{})] \,, \\
        \tilde{f}(v) = \frac{1}{\mathcal{N}\sqrt{\pi}v_0^{}}
        \exp\qty[-\frac{\min(v^2, v_{\rm esc}^2)}{v_0^2}] \,,\\
        \mathcal{N} = {\rm erf}\qty(\frac{v_{\rm esc}^{}}{v_0^{}})
        - \frac{2v_{\rm esc}^{}}{\sqrt{\pi}v_0^{}}e^{-v_{\rm esc}^2/v_0^2} \,.
    \end{gathered}
    \label{eq:halo-speed}
\end{equation}
The distribution vanishes above $v_{\rm DM}^{\rm max} = v_{\rm esc}^{} +
    v_E^{} \simeq 786~{\rm km\,s^{-1}}$, the largest DM speed in the Earth
frame, which sets the upper limit in \cref{eq:dRdER}.

\section{Paleo-detection methodology}
\label{sec:paleo-detection}

In a paleo-detector, DM-induced nuclear recoils can leave damage tracks in
the crystal lattice of the mineral. Provided that the mineral has not
experienced high-temperature environments that anneal the damage, these
tracks survive for millions to billions of years~\cite{Baum:2023cct,
Baum:2024eyr, Hirose:2025jht}, and they can be read out today with
high-resolution imaging. Radioactive decays, spontaneous fission,
neutron-induced recoils, and neutrino scattering also produce tracks and
form the background of the search.

In this section, we outline the paleo-detection methodology for modeling
damage tracks produced by DM-induced nuclear recoils and background
processes. As the target mineral, we consider olivine with composition
${\rm Mg}_{1.8}{\rm Fe}_{0.2}{\rm SiO}_4$ and mass density $3.32~{\rm
g\,cm}^{-3}$. The mass fractions of the four recoil species are denoted by
$\kappa_T^{}$, with $T \in \qty{{\rm Mg}, {\rm Fe}, {\rm Si}, {\rm O}}$,
and the same composition is used for both signal and background spectra.

\subsection{Track formation and response}
\label{sec:srim-track-response}

Nuclear recoil induced by radioactive decays, spontaneous fission, and
scattering of external particles can knock an atom off its lattice site.
The knock-on atom traverses the mineral and creates a cascade of displaced
atoms along the path, if it has enough kinetic energy. The displaced atoms
lead to vacancies or interstitial defects in the mineral lattice, and a
series of these defects can be reconstructed as a damage track.

Higher-energy recoils produce longer tracks on average, but the recoiling
ion scatters with lattice atoms probabilistically, so $E_R$ does not
uniquely fix the track length $x$. The differential track-length spectrum
is then \cite{Fung:2025cub}
\begin{equation}
    \begin{split}
        \MoveEqLeft[7]
        \dv{R}{x}
        = \sum_T\kappa_T^{}\int\dd E_R\,
        \mathcal{P}_T^{}\qty(x \mid E_R)\,              \\
         & \times \mathcal{P}_{T,{\rm track}}^{}(E_R)\,
        \dv{R_T}{ E_R} \,,
    \end{split}
    \label{eq:dRdx}
\end{equation}
where $x$ is the length of a recoil track, and the mass fractions $\kappa_T^{}$
convert the rates per unit mass of species $T$ into the track rate $R$ per
unit mineral mass.
Here, we introduce two track response factors,
$\mathcal{P}_{T,{\rm track}}^{}(E_R)$ and $\mathcal{P}_T^{}(x \mid E_R)$.
The former, $\mathcal{P}_{T,{\rm track}}^{}(E_R)$, is the probability that a
recoil forms a track in our simulation, while the latter, $\mathcal{P}_T^{}(x \mid E_R)$, is the conditional probability density of its length given that a track
is formed, normalized such that $\int\dd x\,\mathcal{P}_T^{}(x \mid E_R) = 1$.

To obtain the two response factors, we employ the Monte Carlo simulation
code \texttt{TRIM} of the \texttt{SRIM} package~\cite{Ziegler:2010bzy},
which calculates ion transport in an amorphous target under the binary
collision approximation. Both response factors depend on the recoil
species and the composition and density of the mineral, so the simulations
are run separately for the four recoil species.

\begin{figure}[t]
    \centering
    \includegraphics[width=0.85\columnwidth]{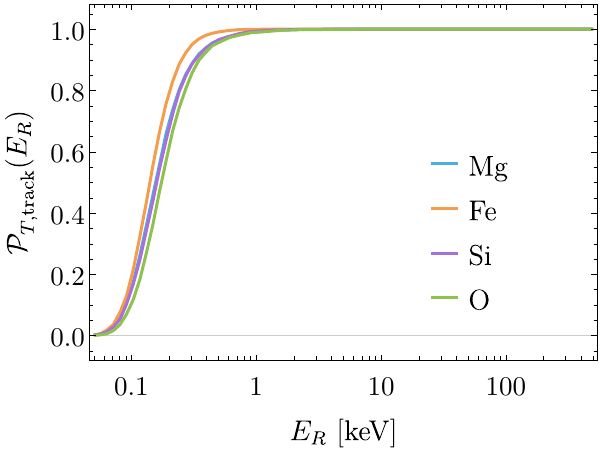}
    \caption{Track-formation probability for the four recoil species in
    olivine.}
    \label{fig:prob_track_formation}
\end{figure}

In each simulation, \texttt{TRIM} follows the recoiling ion through the
target material and outputs a list of the collision sites of displaced
atoms. We run it in the quick Kinchin--Pease mode, which follows only the
primary recoiling ion and estimates the secondary displacements
analytically. The simulation runs until the ion kinetic energy drops below
a threshold value. We refer to this ordered list of the collision sites as
the history of the recoiling ion. Since a history with a single collision
site results in a point-like defect and is not reconstructible as a track,
we classify ion histories with at least two collision sites as
track-forming events. With this definition, the track-formation
probability is given by
\begin{equation}
    \mathcal{P}_{T,{\rm track}}^{}(E_R)
    = \frac{N_{T, {\rm track}}(E_R)}{N_{T, {\rm sim}}(E_R)} \,,
    \label{eq:track-formation-probability}
\end{equation}
where $N_{T,{\rm sim}}(E_R)$ is the number of simulated ions of species $T$ at an incident energy $E_R$ and $N_{T,{\rm track}}(E_R)$ is the number of those that form a track.
As shown in \cref{fig:prob_track_formation}, the track-formation
probability suppresses the contribution of sub-keV recoils to the
predicted track-length spectrum, whereas recoils above about 1 keV almost
always produce a track within our simulation.

\begin{figure*}[t]
    \centering
    \includegraphics[width=0.85\textwidth]{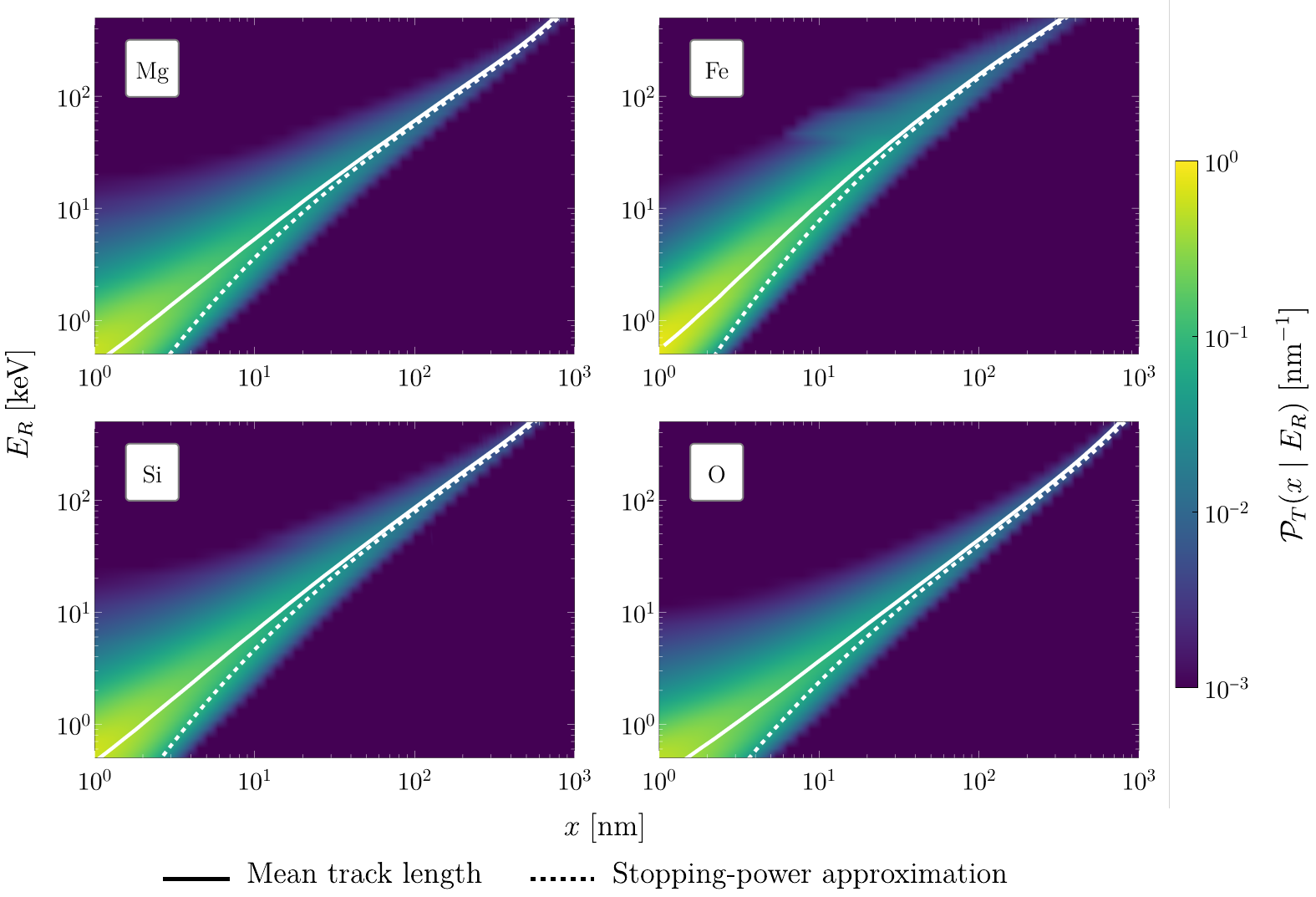}
    \caption{Smoothed conditional probability density
    $\mathcal{P}_T(x \mid E_R)$ of reconstructed track
    lengths for the four recoil species in olivine with $\sigma_x^{} = 1~{\rm nm}$.
    The color scale is logarithmic in ${\rm nm}^{-1}$
    with a display floor at $10^{-3}~{\rm nm}^{-1}$.
    The solid curves show the mean reconstructed length conditional
    on track formation, and the dotted curves show the
    stopping-power approximation.}
    \label{fig:prob_track_formation_density}
\end{figure*}

For each track-forming history, we reconstruct a curve through the
three-dimensional positions of the collision sites using the
resolution-dependent B\'ezier prescription (see
\Cref{app:track-response}). The reconstructed lengths are used to estimate
$\mathcal{P}_T(x \mid E_R)$ for a spatial resolution of $\sigma_x^{} =
1~{\rm nm}$ and $10~{\rm nm}$. We smooth the resulting histograms as
described in \Cref{app:track-response} and use the smoothed responses in
\cref{eq:dRdx} for both the signal and the backgrounds.
\Cref{fig:prob_track_formation_density} shows the conditional probability
density of the reconstructed track lengths for each recoil species. The
typical track length increases with recoil energy. For comparison, we also
estimate the track length using the stopping power $S_T(E) \equiv \left. -
\dd E/\dd x \right|_T^{} > 0$ of nucleus $T$ as
\begin{equation}
    x_T^{}(E_R) \simeq \int_0^{E_R} \frac{\dd E}{S_T(E)}  \,.
\end{equation}
Previous studies~\cite{Baum:2018tfw, Baum:2021jak} use this approximation
to obtain the track-length distribution from the nuclear recoil spectrum.
The stopping-power approximation (dotted curves)
overestimates the mean reconstructed length
(solid curves) at low recoil energies, but the two agree well at higher
energies.

\subsection{Readout and expected counts}
\label{sec:paleo-readout}

The track-length distribution in \cref{eq:dRdx} is measured with a finite
resolution, which we implement through a Gaussian readout window. The
track rate in the $i$th readout bin is given by
\begin{align}
      & R_i(x_i^{\rm left}, x_i^{\rm right}) \nonumber                                  \\
    = & \int_{\sigma_x^{}/2}^\infty \dd x' \, W(x'; x_i^{\rm left}, x_i^{\rm right}) \,
    \eval{\dv{R(x)}{x}}_{x=x'} \,,
    \label{eq:tracknumber}
\end{align}
where the window function is
\begin{equation}
    \begin{split}
          & W(x'; x_i^{\rm left}, x_i^{\rm right}) \\
        = & ~\frac{1}{2} \Biggl[
        {\rm erf}\qty(\frac{x' - x_i^{\rm left}}{\sqrt{2}\sigma_x^{}})
        - {\rm erf}\qty(\frac{x' - x_i^{\rm right}}{\sqrt{2}\sigma_x^{}}) \Biggr] \,,
    \end{split}
    \label{eq:readout-window}
\end{equation}
with $x_i^{\rm left}$ and $x_i^{\rm right}$ the left and right bin
edges. Tracks shorter than $\sigma_x^{}/2$ cannot be resolved, which sets the
lower limit of the integral~\cite{Baum:2021jak}.
For a sample of mass $M_{\rm sample}$ and age $t_{\rm age}$, the expected
signal count in bin $i$ is
\begin{equation}
    s_i^{} (m_\chi^{}, c)
    = M_{\rm sample}t_{\rm age}R_i(m_\chi^{},c),
    \label{eq:signal-event-count}
\end{equation}
where $c \in \qty{b_\chi,\, \mu_\chi^{},\, d_\chi,\, a_\chi^{}}$ is the
electromagnetic coupling of \cref{eq:Lint_Dirac}.

We study three benchmark configurations of olivine, a $10~{\rm mg}$ sample
read out with $\sigma_x^{} = 1~{\rm nm}$ and $100~{\rm g}$ samples read
out with $\sigma_x^{} = 1~{\rm nm}$ and $10~{\rm nm}$. All use a sample
age of $1~{\rm Gyr}$ and logarithmically spaced track-length bins from $1$
to $1000~{\rm nm}$, each no narrower than $\sigma_x^{}$.

\subsection{Backgrounds}

We consider three sources of background: neutrinos, radiogenic neutrons,
and isolated $^{234}{\rm Th}$ recoils from $^{238}{\rm U}$ decays. To
obtain their track-length distributions, we take only the neutrino fluxes
and the neutron-induced recoil spectra from
\texttt{paleoSpec}~\cite{Baum:2021jak}, and fold them with our own track
response factors calculated with \texttt{TRIM}, the same as for the
signal. All three background spectra are then binned with the readout
window of \cref{eq:tracknumber}.

\subsubsection{Neutrino-induced backgrounds}

Solar neutrinos (sol\,$\nu$), the diffuse supernova neutrino background
(DSNB), atmospheric neutrinos (atm\,$\nu$), and the Galactic supernova
neutrino background (GSNB) produce nuclear recoils through coherent
elastic neutrino--nucleus scattering. For each component, the recoil
spectrum is given by
\begin{equation}
    \dv{R_{\nu,T}}{E_R}
    = \int_{E_{\nu,\min}}^\infty
    \frac{\dd E_\nu}{m_T^{}}\,
    \dv{\Phi_\nu}{E_\nu}\,
    \dv{\sigma_{\nu T}}{E_R}\,,
    \label{eq:neutrino-background-recoil}
\end{equation}
where $\dv*{\Phi_\nu}{E_\nu}$ is the
differential flux of that component, and $E_\nu$ is the neutrino energy
with $E_{\nu,\min} \simeq \sqrt{\mathstrut\flatfrac{m_T^{}E_R}{2}}$.
The differential cross section for the coherent neutrino-nucleus scattering is given by
\begin{equation}
    \begin{split}
        \MoveEqLeft[5]
        \dv{\sigma_{\nu T}}{E_R}
        = \frac{G_F^2 m_T^{}}{4\pi}
        \qty[A_T - Z_T - \qty(1 - 4\sin^2\theta_W)Z_T]^2 \\
         & \times
        \qty(1 - \frac{m_T^{}E_R}{2E_\nu^2})\abs{F(E_R)}^2,
    \end{split}
    \label{eq:neutrino-background-cross-section}
\end{equation}
where $G_F^{}$ is the Fermi constant, $\theta_W^{}$ is the weak mixing
angle, $F(E_R)$ is the same Helm form factor, and
$A_T$ is the mass number of the target nucleus $T$.

The neutrino fluxes are taken from the tables in \texttt{paleoSpec}. The
solar $\nu$ contribution combines the tabulated continuous spectra and
line components, preserving the integrated flux of each line. The DSNB,
atm\,$\nu$, and GSNB contributions are taken from their own flux tables.

\subsubsection{Radiogenic backgrounds}

Any mineral sample used for paleo-detection is contaminated by traces of
radioactive elements like uranium. In particular, $^{238}{\rm U}$ is
considered the most relevant contaminant and taken as a benchmark to
evaluate radiogenic backgrounds.

The main sources of the radiogenic backgrounds include $\alpha$ particles
produced in the decay chain of $^{238}{\rm U}$ to $^{206}{\rm Pb}$,
recoils of daughter nuclei in the $^{238}{\rm U}$ decay chain, energetic
neutrons from $(\alpha,n)$ reactions and spontaneous fission, and fission
fragments, which can produce numerous tracks with lengths ranging from
${\cal O}(1\,{\rm nm})$ to ${\cal O}(10\,\mu{\rm m})$. Among these
radiogenic backgrounds, fast neutrons and the $^{234}{\rm Th}$ recoil from
the first $\alpha$-decay of $^{238}{\rm U}$ are the relevant backgrounds
to the DM search. Both contributions scale with the $^{238}{\rm U}$ mass
fraction $C_{238}$, for which we take $10^{-10}$ ($0.1~{\rm ppb}$). For
further details of the radiogenic backgrounds and the choice of mineral
samples with low contaminants, see~\cite{Baum:2018tfw, Drukier:2018pdy}.

\paragraph{Radiogenic neutrons.}
The spectrum of neutron-induced nuclear recoils is given by
\begin{equation}
    \dv{R_{n,T}}{E_R}
    = \mathcal{N}_U\,w_T^{}\sum_{a\in T}
    \qty(\dv{R}{E_R})_{T,a} \,,
    \label{eq:neutron-background-recoil}
\end{equation}
where $\mathcal{N}_U = (M_{\rm olivine}/M_{238})(C_{238}/10^{-10})$ with
the molar masses $M_{\rm olivine} = 146.999~{\rm g\,mol}^{-1}$ of our
mineral and $M_{238} = 238.051~{\rm g\,mol}^{-1}$ of $^{238}{\rm U}$.
We use the \texttt{paleoSpec} tables for the recoil spectrum $\qty(\dv*{R}{E_R})_{T,a}$ of an isotope $a$ of element $T$.
These tables are obtained by calculating the neutron energy spectrum from spontaneous fission and $(\alpha,n)$ reactions with \texttt{SOURCES-4A}~\cite{Wilson:SOURCES4A} and by combining it with the neutron scattering cross sections taken from \texttt{TENDL-2017}~\cite{Koning:2012zqy, Sublet2016TENDL, Fleming2015TENDL, Rochman2017TENDL} and the \texttt{JANIS4.0} database~\cite{Soppera:2014zsj}.
We sum the isotope contributions by recoil element and reweight the
supplied ${\rm Mg}_{1.6}{\rm Fe}_{0.4}{\rm SiO}_4$ spectra to our adopted
olivine composition using $w_{\rm Mg}^{} = 1.125$, $w_{\rm Fe}^{} = 0.5$,
and $w_{\rm O}^{} = w_{\rm Si}^{} = 1$.

\paragraph{Thorium-234 recoils.}
$^{234}{\rm Th}$ is the daughter nucleus of the first $^{238}{\rm U}$ $\alpha$-decay and receives a recoil with $E_R \simeq 72~{\rm keV}$, which is large enough for the recoiling $^{234}{\rm Th}$ to produce a track in the mineral.
The $^{234}{\rm Th}$ then promptly undergoes two or three successive $\beta/\gamma$-decays into $^{234}{\rm U}$, but these decays do not leave any permanent tracks.

The subsequent $\alpha$-decay of $^{234}{\rm U}$ has a half-life of
$t_{1/2}(^{234}{\rm U}) = 2.455\times10^5~{\rm yr}$. Given this relatively
long half-life of $^{234}{\rm U}$ and the long half-life of $^{238}{\rm
U}$, $t_{1/2}(^{238}{\rm U}) = 4.468\times10^9~{\rm yr}$, which is
somewhat longer than mineral ages, a number of $^{234}{\rm Th}$ recoil
tracks will remain isolated only until a chain of the subsequent
$\alpha$-decays gives rise to additional recoils of daughter nuclei,
resulting in a sequence of tracks connected to each other. A previous
study~\cite{Baum:2018tfw} assumes that the latter clustered tracks can be
identified as radiogenic and rejected with high-resolution readout. Under
this assumption, the relevant background arises from the isolated
$^{234}{\rm Th}$ tracks. For $t_{1/2}(^{234}{\rm U}) \ll t_{\rm age}^{}$,
the number of such tracks per unit mineral mass saturates at
\begin{equation}
    N_{\rm Th} \simeq
    \frac{C_{238}N_A}{M_{238}}
    \frac{t_{1/2}(^{234}{\rm U})}{t_{1/2}(^{238}{\rm U})},
    \label{eq:thorium-background-counts}
\end{equation}
where $N_A$ is Avogadro's constant.
For $t_{\rm age} = 1~{\rm Gyr}$, these isolated tracks are one in $2.8\times10^3$ of all
$^{234}{\rm Th}$ recoils produced.

The $^{234}{\rm Th}$ kinetic energy from the $^{238}{\rm U}$
$\alpha$-decay is monochromatic at $E_R\simeq72\,\textrm{keV}$, which
corresponds to $x_{\rm Th}^{} \simeq 26.1~{\rm nm}$ under the
stopping-power approximation. We simulate the transport of a
$72\,\textrm{keV}$ $^{234}{\rm Th}$ in olivine with \texttt{TRIM} and
obtain the conditional probability density $\mathcal{P}_\text{Th}^{}\qty(x
\mid 72\,\textrm{keV})$ (\cref{fig:Th-response-1nm}).
The track-length distribution is then given by
\begin{equation}
    \dv{R_{\rm Th}}{x}
    \simeq \frac{N_{\rm Th}}{t_{\rm age}} \,
    \mathcal{P}_{\rm Th}^{}\qty(x \mid 72\,{\rm keV}) \,,
    \label{eq:thorium-background-spectrum}
\end{equation}
where we approximate $\mathcal{P}_{{\rm Th},{\rm track}}^{}(72\,{\rm keV})\simeq 1$.

\begin{figure}[t]
    \centering
    \includegraphics[width=0.9\columnwidth]{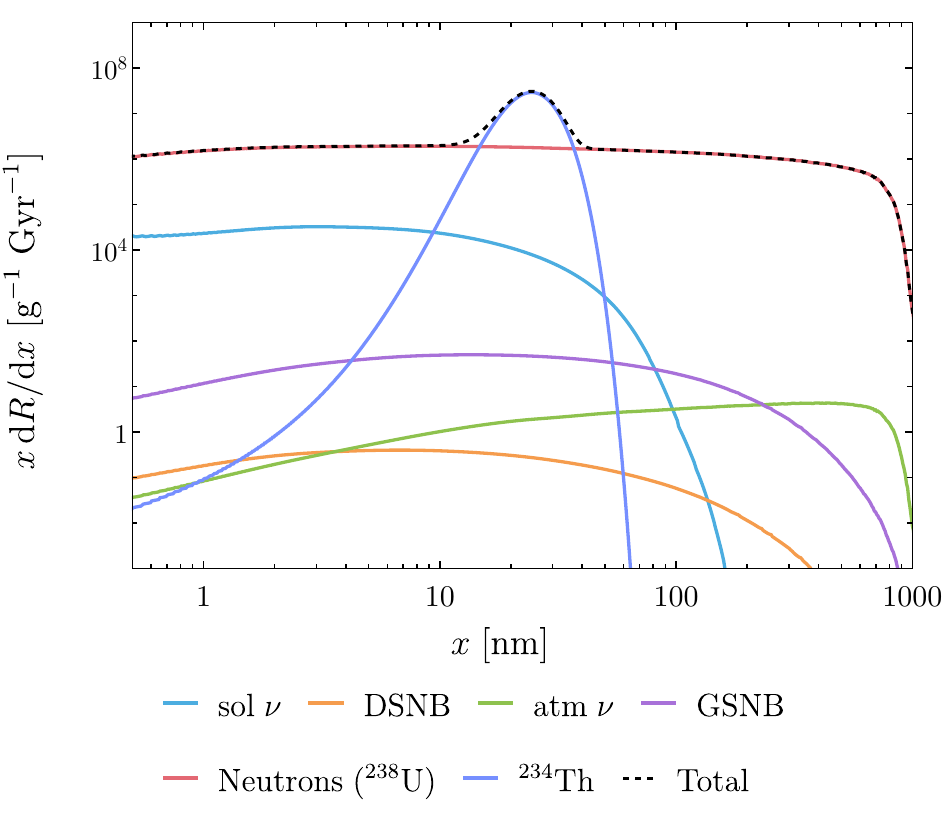}
    \caption{Track-length distributions of the backgrounds for $\sigma_x^{} = 1~{\rm nm}$.
    The adopted $^{238}{\rm U}$ mass fraction is $10^{-10}$
    ($0.1~{\rm ppb}$) and the sample age is $1~{\rm Gyr}$.
    }
    \label{fig:all-backgrounds}
\end{figure}

\Cref{fig:all-backgrounds} shows the resulting track-length distributions of the
six background components, solar $\nu$ (light blue), DSNB (orange), atm\,$\nu$
(green), GSNB (purple), radiogenic neutrons (red) and $^{234}{\rm Th}$
recoils (dark blue), together with their sum (black dashed), before the readout. For $\sigma_x=10~{\rm nm}$ the distributions are nearly identical, since the resolution enters only through the reconstruction. For the
adopted $^{238}{\rm U}$ mass fraction, the radiogenic neutrons dominate the
total over almost the whole track-length range, the $^{234}{\rm Th}$ recoils
add a peak near $x_{\rm Th}^{}$, and the neutrino backgrounds lie well below
the neutrons.

\subsection{Statistical analysis}
\label{sec:paleo-statistics}

We now estimate the expected sensitivity to each electromagnetic coupling
using a binned likelihood. The track-length dependence allows a signal to
be distinguished statistically from changes in the background
normalizations. At each fixed DM mass, the likelihood is
\begin{equation}
    \begin{split}
        \MoveEqLeft[5]\mathcal{L}(c,\boldsymbol\beta)
        = \prod_i \operatorname{Pois}
        \qty( n_i^{}\,\middle|\,s_i^{}(m_\chi^{},c) + \sum_j\beta_j B_{ij} )  \\
         & \times \prod_k \exp\!\qty[ -\frac{(\beta_k - 1)^2}{2\delta_k^2} ],
    \end{split}
    \label{eq:coupling-likelihood}
\end{equation}
where $n_i^{}$ is the bin count and $B_{ij}$ is the nominal expected
background count in bin $i$ from component $j$, obtained with the same
sample mass and age as in \cref{eq:signal-event-count}. To allow for
uncertainties in the background normalizations, each component carries a non-negative
factor $\beta_j$ with nominal value unity. The neutron and
$^{234}{\rm Th}$ components share the $^{238}{\rm U}$ normalization,
$\beta_{\rm n}^{} = \beta_{\rm Th}^{} \equiv \beta_{\rm U}^{}$, so
there are five independent factors $\beta_k$, each constrained by a
Gaussian term of fractional width $\delta_k$.

Following the benchmark assumptions of a previous paleo-detector
study~\cite{Fung:2025cub}, we take $\delta_k = 14\%$ for the solar $\nu$
flux, $100\%$ each for DSNB, GSNB, and atmospheric fluxes, and $1\%$ for
the common $^{238}{\rm U}$ normalization. We use a background-only Asimov
dataset, $n_i^{} = \sum_j B_{ij}$, representing the nominal background
expectation without statistical fluctuations, and the ${\rm CL}_s$ method,
which avoids excluding signals to which the data are insensitive, in its
asymptotic form for the median expected limit. At each tested $\abs{c}$,
we maximize \cref{eq:coupling-likelihood} over the normalization factors.
For this dataset the global maximum is at $c = 0$ and $\boldsymbol\beta =
\mathbf 1$, so the profile-likelihood statistic and the corresponding
${\rm CL}_s$ value are
\begin{equation}
    \begin{split}
        q_A^{}(c)         & = -2\ln\frac{\mathcal{L}(c,\widehat{\boldsymbol\beta}_c)}
        {\mathcal{L}(0,\mathbf1)}\,,                                                  \\
        {\rm CL}_{s,A}(c) & = {\rm erfc}\qty(\sqrt{\frac{q_A^{}(c)}{2}})\,,
    \end{split}
    \label{eq:coupling-projection}
\end{equation}
where $\widehat{\boldsymbol\beta}_c$ denotes the conditional best-fit
normalizations.


\section{Signal spectra and projected sensitivity}
\label{sec:sensitivity}

\begin{figure}[t]
    \centering
    \includegraphics[width=0.9\columnwidth]{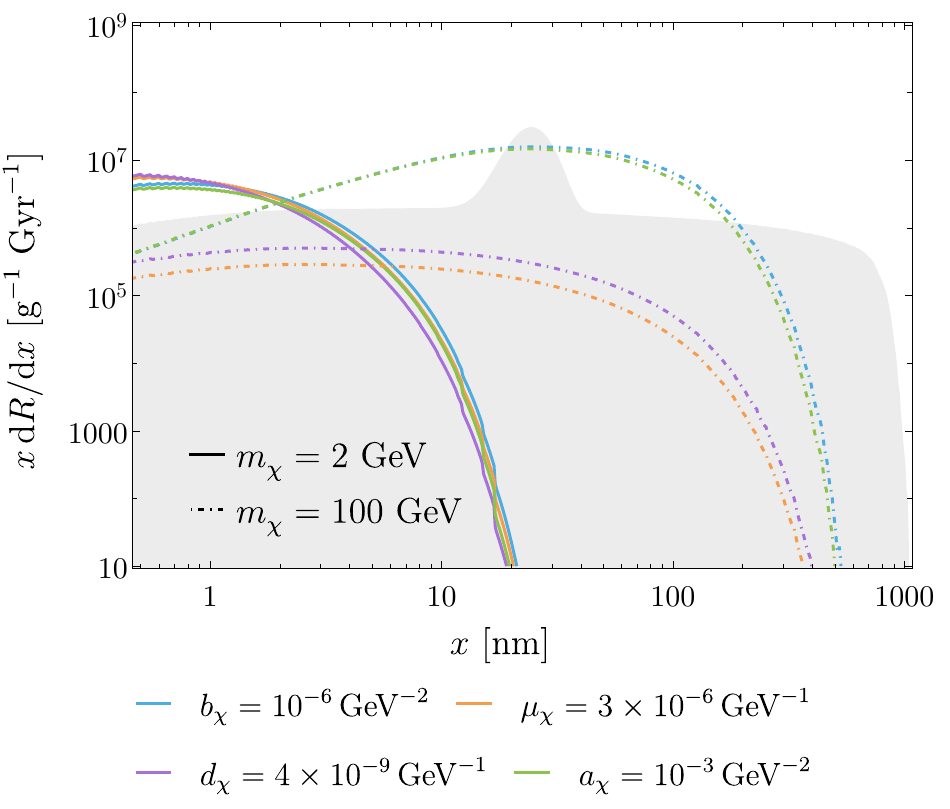}
    \caption{DM-induced track-length spectra $x\,\dd R/\dd x$ in olivine
    for $\sigma_x^{} = 1~{\rm nm}$, at the
    benchmark couplings and masses given in the legend.
    The gray shading marks the region below the total background.
    }
    \label{fig:distribution-srim}
\end{figure}

To illustrate the spectral shapes, we consider the benchmark couplings
$b_\chi = 10^{-6}~{\rm GeV}^{-2},~\mu_\chi^{} = 3\times10^{-6}~{\rm
GeV}^{-1},~d_\chi = 4\times10^{-9}~{\rm GeV}^{-1}$ and $a_\chi^{} =
10^{-3}~{\rm GeV}^{-2}$, each evaluated at $m_\chi^{} = 2$ and $100~{\rm
GeV}$. We compute the track-length spectrum of \cref{eq:dRdx} for each of
the four couplings in turn, with the other three set to zero.
\Cref{fig:distribution-srim} shows the resulting spectra for the charge
radius (blue), magnetic dipole (orange), electric dipole (purple), and
anapole (green), before the readout.

As expected, lighter DM produces softer recoils and hence shorter tracks,
with the $2~{\rm GeV}$ spectra ending at about $20~{\rm nm}$ and the
$100~{\rm GeV}$ spectra extending to several hundred nm. The different
energy and velocity dependence of the four interactions in
\cref{eq:diff_xsec} also changes the spectral shape. The dipole spectra,
enhanced at low recoil energy by the $1/E_R$ terms, fall off at shorter
track lengths than the charge-radius and anapole spectra.

\begin{figure*}[t]
    \centering
    \includegraphics[width=0.85\textwidth]{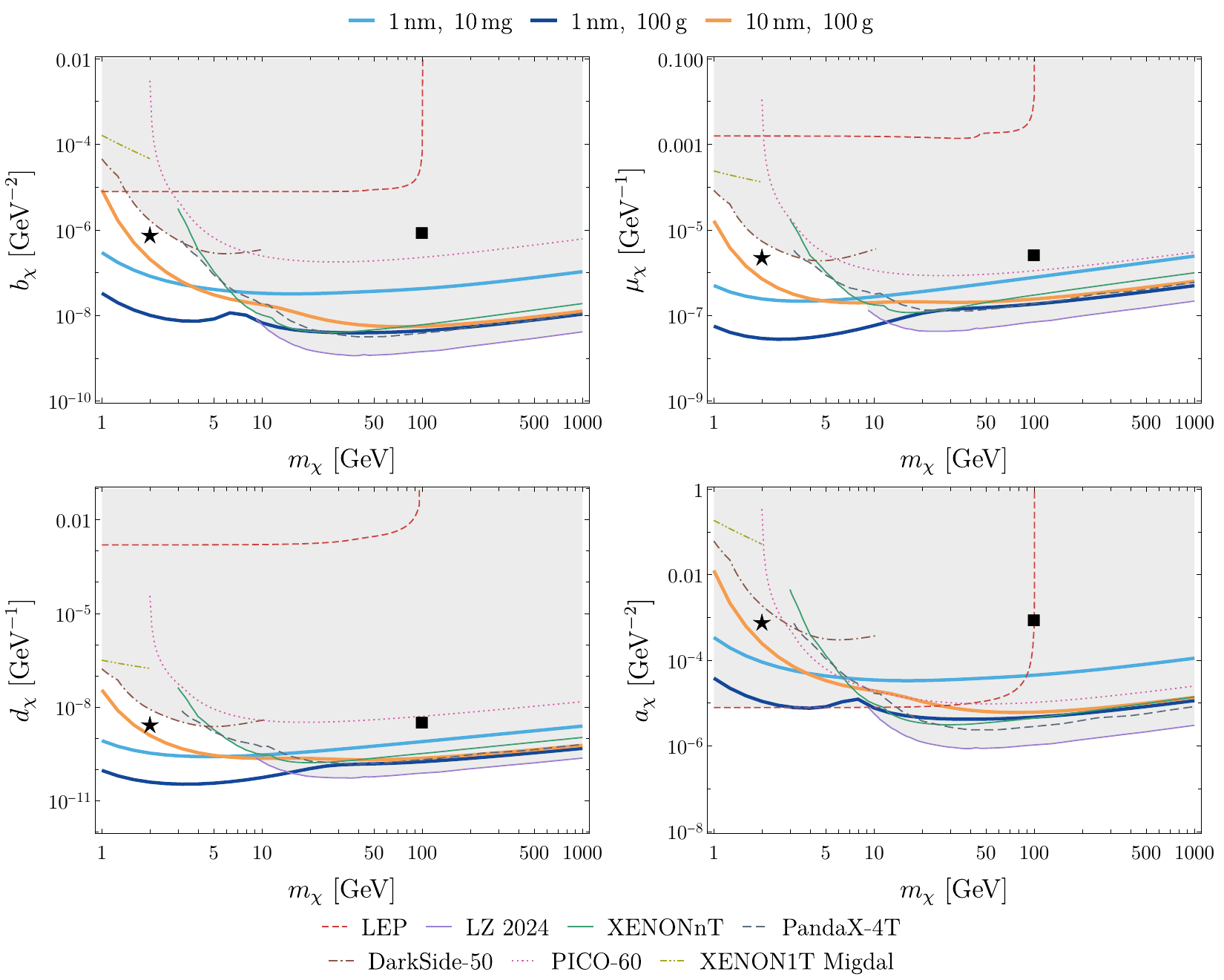}
    \caption{Expected $90\%$ ${\rm CL}_s$ upper limits on the four
    electromagnetic couplings for a $1~{\rm Gyr}$ olivine sample.
    Stars ($m_\chi^{} = 2~{\rm GeV}$) and squares ($100~{\rm GeV}$) mark the
    benchmarks of \cref{fig:distribution-srim}.
    The gray region is excluded by direct-detection or LEP, and the red dashed
    line shows the LEP bound~\cite{Zhang:2022ijx}.
    }
    \label{fig:coupling-limits}
\end{figure*}

Whether these spectra can be distinguished from the background depends on
the coupling strength and on the DM mass. Track formation sets in at
recoil energies of about $0.1~{\rm keV}$ (see
\cref{fig:prob_track_formation}), and producing such a recoil of the
lightest nucleus in olivine, i.e., oxygen, requires $m_\chi^{} \gtrsim
0.34~{\rm GeV}$ for $v_{\rm DM}^{\rm max} = 786~{\rm km\,s^{-1}}$. We
therefore scan $m_\chi^{}$ and, at each mass, derive the expected $90\%$
${\rm CL}_s$ upper limit on each coupling with the likelihood of
\cref{sec:paleo-statistics}, for the three mineral configurations of
\cref{sec:paleo-readout}. The results are shown in
\cref{fig:coupling-limits}.

The projected limits weaken at low masses, where DM-induced recoils become
too soft to form resolvable tracks, making a high-resolution readout more
crucial than a large mineral sample. At high masses, the mineral volume
becomes the biggest limiting factor, and increasing the resolution hardly
improves the limits, since heavy DM leaves tracks of $\mathcal{O}(100\,
\textrm{nm})$, much longer than the resolution $\sigma_x$.

For comparison, we combine the direct-detection searches that are most
sensitive in the displayed mass range, using the published electromagnetic
event-rate matrices~\cite{Ibarra:2024mpq} where available and rescaled
spin-independent limits otherwise (\Cref{app:lz-recast}). The thin lines
in \cref{fig:coupling-limits} show the searches that set the strongest
limit at some mass in the displayed range. The bounds from the LEP
electron--positron collider~\cite{Zhang:2022ijx} assume Dirac DM whose
moments arise from couplings to the hypercharge gauge boson, which also
fix its coupling to the $Z$ boson.

The $10~{\rm mg}$ and $100~{\rm g}$ ($10~{\rm nm}$) configurations improve
on the strongest direct-detection limit below $m_\chi^{} \simeq
6$--$9~{\rm GeV}$, depending on the coupling, and the $100~{\rm g}$
($1~{\rm nm}$) configuration below $9$--$15~{\rm GeV}$. At $m_\chi^{}
\simeq 3~{\rm GeV}$ the improvement in the coupling is about an order of
magnitude for the $10~{\rm mg}$ sample and about two orders of magnitude
for the $100~{\rm g}$ ($1~{\rm nm}$) sample, and it grows toward lower
masses. For the $100~{\rm g}$ ($10~{\rm nm}$) sample, which loses the
tracks of light DM shorter than $\sigma_x^{}/2$, it stays below an order
of magnitude. For the anapole, LEP already excludes the region where the
projected limits improve on direct-detection, provided the hypercharge
effective theory holds at collider energies.

\section{Application to lepton-portal dark matter}
\label{sec:UVmodel}

The projected limits of \cref{sec:sensitivity} improve on direct-detection
for DM lighter than about $10~{\rm GeV}$. Thermal Dirac DM in this mass
range with sizable electromagnetic form factors arises in a renormalizable
lepton-portal model with a Dirac singlet fermion and a scalar doublet, in
which the form factors are induced at one loop.

\subsection{Model and induced electromagnetic interactions}
\label{sec:portal-model}
The lepton-portal interaction couples DM to the SM lepton doublets~\cite{Chang:2013oia, Bai:2014osa, Ibarra:2015fqa, Kawamura:2020qxo},
\begin{equation}
    \mathcal{L}_{\rm portal}
    = -\sum_{\ell=e,\mu,\tau}\lambda_\ell\,
    \overline{L_\ell}\,\widetilde{\eta}\,\chi_R
    + {\rm h.c.} \,,
    \label{eq:lepton-portal-yukawa}
\end{equation}
where $L_\ell$ is a left-handed lepton doublet and
$\eta$ is a new scalar doublet with hypercharge $1/2$,
defined as
\begin{equation}
    L_\ell = \pmqty{\nu_{L\ell}^{} \\ \ell_L^{}} \,,
    \quad
    \eta = \pmqty{H^+ \\ \qty(H + iA)/\sqrt{2}}
\end{equation}
and $\widetilde{\eta} = i \sigma_2^{} \eta^*$. The right-handed component
of $\chi$ is $\chi_R^{} = P_R^{} \chi$ with $P_R^{} = \qty(1 + \gamma_5^{})/2$.
A global $\mathbb{Z}_2$ symmetry makes $\chi$ and $\eta$ odd while
the SM fields are even. We take $\chi$ to be
the lightest odd state, so it is stable and serves as DM.

In the lepton-portal model, the light mass window below $10~{\rm GeV}$ is
viable when the neutral scalar $H$ has a light mass well below the
electroweak scale while $H^+$ and $A$ have electroweak-scale
masses~\cite{Okawa:2020jea}. If the three scalars are degenerate, a
thermal Dirac fermion annihilates through the $s$-wave process
$\chi\bar\chi \to \ell^+\ell^-$ with a branching ratio of about one half,
which is excluded below $m_\chi^{} \simeq 10~{\rm GeV}$ by the cosmic
microwave background (CMB) observations~\cite{Planck:2018vyg,
Slatyer:2015jla}. With a light $H$, the annihilation proceeds dominantly
into neutrinos and the CMB bound is evaded. This light-scalar scenario
requires approximate relations among the quartic couplings in the scalar
potential. The general scalar potential in this model is
\begin{equation}
    \begin{split}
        \MoveEqLeft[3]
        V = m_1^2 \abs{\Phi}^2 + m_2^2 \abs{\eta}^2
        + \lambda_1 \abs{\Phi}^4 + \lambda_2 \abs{\eta}^4                          \\
         & + \lambda_3 \abs{\Phi}^2 \abs{\eta}^2
        + \lambda_4 \abs{\Phi^\dagger \eta}^2                                      \\
         & + \frac{\lambda_5}{2} \qty[ \qty(\Phi^\dagger \eta)^2 + {\rm h.c.}] \,,
    \end{split}
\end{equation}
where $\Phi = \pmqty{0,\, (v_h^{} + h)/\sqrt{2}}^{\rm T}$ is the SM Higgs
doublet in the unitary gauge, with the Higgs boson $h$ and the vacuum
expectation value $v_h^{} = 1/\sqrt{\mathstrut\sqrt2 G_F^{}} \simeq
    246~{\rm GeV}$.
We take the potential parameters to be real without loss of generality
and $\expval{\eta} = 0$, which preserves the $\mathbb{Z}_2$ symmetry. The mass
splittings among the extra scalars are set by the quartic couplings to
$\Phi$,
\begin{align}
    m_{H^\pm}^2 - m_H^2 & = -\frac{\qty(\lambda_4 + \lambda_5)v_h^2}{2} \,,
    \nonumber                                                               \\
    m_{H^\pm}^2 - m_A^2 & = -\frac{\qty(\lambda_4 - \lambda_5)v_h^2}{2} \,.
\end{align}
There are three relevant constraints on the mass spectrum of the extra
scalars. First, LEP requires a charged-scalar mass above $100~{\rm GeV}$~\cite{Barbieri:2006dq, Pierce:2007ut, Lundstrom:2008ai}.
For $m_H^{} \ll
    v_h^{}$, the relation for $m_{H^\pm}^2 - m_H^2$ then gives $\lambda_4 +
    \lambda_5 \simeq -2m_{H^\pm}^2/v_h^2$. Second, precision measurements of
the electroweak observables, especially the oblique $T$ parameter, require
$H^+$ and $A$ to be almost degenerate, so that $\lambda_4 - \lambda_5
    \simeq 0$. Lastly, for $m_H < m_h/2$, the bound on the invisible Higgs decay $h \to HH$
strongly constrains the coupling between $H$ and $\Phi$, so that
$\lambda_3 + \lambda_4 + \lambda_5 \simeq 0$. Together, these relations
fix the quartic couplings in terms of the charged-scalar mass, $\lambda_3 \simeq
    -2\lambda_4 \simeq -2\lambda_5 \simeq 2m_{H^\pm}^2/v_h^2$.
This realization and its experimental constraints are discussed in more
detail elsewhere (see~\cite{Okawa:2020jea, Iguro:2022tmr, Higuchi:2023kbt}).

The electromagnetic form factors of $\chi$ arise from one-loop diagrams in
which a photon attaches to the internal SM lepton or charged scalar $H^+$
(photon penguins)~\cite{Ibarra:2015fqa, Kawamura:2020qxo}. They depend
only on the lepton masses and three model parameters, $\lambda_\ell$,
$m_\chi^{}$ and $m_{H^\pm}^{}$,
\begin{subequations}
    \label{eq:lepton-portal-matching}
    \begin{align}
        b_\chi      & = \sum_{\ell=e,\mu,\tau} \frac{eQ_\ell \abs{\lambda_\ell}^2}{16\pi^2m_\chi^2} \, \hat{b}_\chi (\xi,\epsilon_\ell^{}) \,,       \\
        \mu_\chi^{} & = \sum_{\ell=e,\mu,\tau} \frac{eQ_\ell \abs{\lambda_\ell}^2}{16\pi^2m_\chi^{}} \, \hat{\mu}_\chi^{} (\xi,\epsilon_\ell^{}) \,, \\
        a_\chi^{}   & = \sum_{\ell=e,\mu,\tau} \frac{eQ_\ell
        \abs{\lambda_\ell}^2}{16\pi^2m_\chi^2} \, \hat{a}_\chi^{}
        (\xi,\epsilon_\ell^{}) \,,                                                                                                                   \\
        d_\chi      & = 0 \,.
    \end{align}
\end{subequations}
Here, $Q_\ell = -1$, $\xi = m_{H^\pm}^2/m_\chi^2$, and
$\epsilon_\ell^{} = m_\ell^2/m_\chi^2$.
The loop functions are given in \Cref{app:portal-matching}.
Because the one-loop photon vertex involves only $\abs{\lambda_\ell}^2$, no CP-violating phase enters and $d_\chi = 0$ at one loop.

The analogous diagrams with a $Z$ boson ($Z$ penguins) also contribute and
are significant when there is a large mass splitting between $H$ and
$A$~\cite{Iguro:2022tmr, Okawa:2025sam}. They induce a vector-current
interaction between DM and nucleons,
\begin{equation}
    \mathcal{L}_{\rm eff} \supset \sum_{N=p,n} C_{V,N}^Z \, \bar{\chi} \gamma_\mu^{} \chi \, \bar{N} \gamma^\mu  N \,,
\end{equation}
where in the $m_\chi^{} \ll m_H^{}, m_A^{}$ limit, we find
\begin{equation}
    \begin{split}
        \MoveEqLeft[2]
        C_{V,N}^Z
        \simeq
        \frac{1}{128\pi^2}
        \frac{g^2 g_{V,N}^{}}{m_Z^2c_W^2} \\
         & \times
        \sum_\ell \abs{\lambda_\ell}^2
        \qty[1 - \frac{m_A^2 + m_H^2}{2\qty(m_A^2 - m_H^2)}
        \log\qty(\frac{m_A^2}{m_H^2}) ] \,.
    \end{split}
    \label{eq:Zpen2}
\end{equation}
Here, $g$ is the ${\rm SU}(2)_L$ gauge coupling, $s_W^{} = \sin\theta_W$,
$c_W^{} = \cos\theta_W$, $g_{V,p}^{} = 1/2 - 2s_W^2$,
and $g_{V,n}^{} = -1/2$.
Like the charge-radius operator, this DM vector current contributes to
elastic scattering.
For each target nucleus $T$, we define
\begin{equation}
    b_{\chi,T}^{\rm eff}
    = b_\chi - \frac{C_{V,p}^Z}{e} - \frac{A_T - Z_T}{eZ_T}C_{V,n}^Z \,.
    \label{eq:portal-effective-radius}
\end{equation}
The factors $1/e$ convert the contact coefficients to the normalization
of the electromagnetic coefficients in \cref{eq:diff_xsec}, where the
prefactor $\alpha = e^2/(4\pi)$ already includes the nuclear photon coupling.
The cross section is then given by \cref{eq:diff_xsec} with $b_\chi$
replaced by $b_{\chi,T}^{\rm eff}$.

\subsection{Projected sensitivity in model parameter space}
\label{sec:portal-sensitivity}

We consider the muon portal, $\lambda_\mu \neq 0$ and $\lambda_e =
\lambda_\tau = 0$. The magnetic dipole, the $Z$ penguin and, for
$m_\chi^{} \gg m_\ell^{}$, the relic abundance do not depend on the lepton
flavor, whereas $b_\chi$ and $a_\chi^{}$ depend on it logarithmically
through $\epsilon_\ell^{}$. For an electron portal, the momentum transfer
in nuclear recoils exceeds the electron mass and the static form factors
in \cref{eq:lepton-portal-matching} do not apply. We fix the heavy scalar
masses to $m_{H^\pm}^{} = m_A^{} = 300~{\rm GeV}$. The light neutral
scalar is specified through $r = m_\chi^{}/m_H^{}$.

Since the model induces several form factors together with the $Z$
penguin, the projected paleo-detection limits are evaluated using the full
cross section of \cref{eq:diff_xsec} with non-vanishing $b_{\chi,T}^{\rm
eff}$, $\mu_\chi^{}$ and $a_\chi^{}$, including the interference between
$b_{\chi,T}^{\rm eff}$ and $\mu_\chi^{}$. The resulting recoil rate is
passed through the track response and the likelihood of
\cref{sec:paleo-statistics}. The direct-detection bounds are evaluated in
the same way for the nuclei of each search (\Cref{app:dd-portal}).

We compute the relic abundance of Dirac DM with equal $\chi$ and
$\bar\chi$ abundances using \texttt{micrOMEGAs}~\cite{Alguero:2023zol} and
fix $\abs{\lambda_\mu}$ by $\Omega_\chi h^2 = 0.120 \pm
0.001$~\cite{Planck:2018vyg}. The annihilation proceeds through $t$- and
$u$-channel exchange of the scalars (\cref{app:portal-matching}). At
leading order in the relative velocity and neglecting the muon mass, the
$s$-wave annihilation into muons,
\begin{equation}
    \sigma v(\chi\bar\chi \to \mu^+\mu^-)
    = \frac{\abs{\lambda_\mu}^4 m_\chi^2}{32\pi\qty(m_\chi^2 + m_{H^\pm}^2)^2} \,,
    \label{eq:portal-annihilation-mumu}
\end{equation}
does not depend on $m_H^{}$, so the CMB bound on $\abs{\lambda_\mu}$ is the same
for degenerate scalars ($m_H^{}=m_{H^\pm}^{}$) and for a light $H$ ($m_H^{}\ll m_{H^\pm}^{}$).

\begin{figure}[t]
    \centering
    \includegraphics[width=0.9\columnwidth]{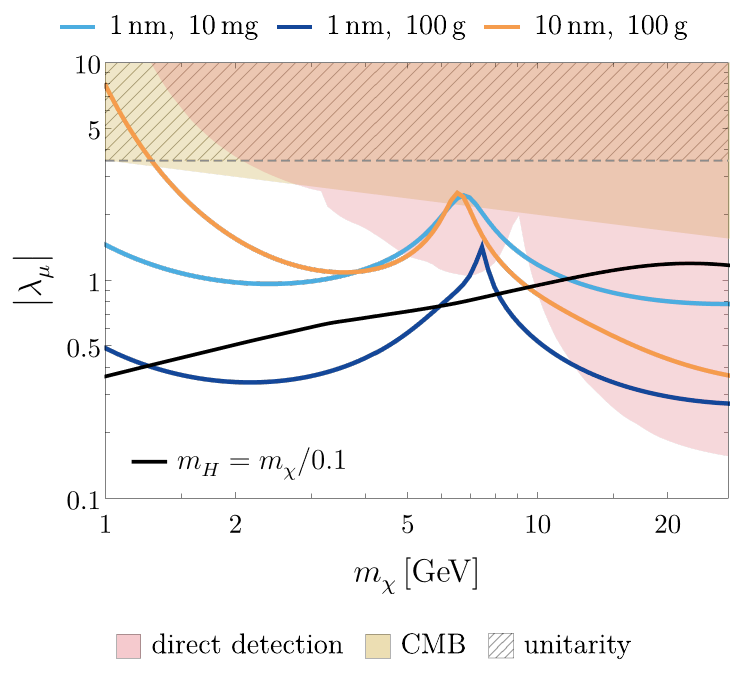}
    \caption{Projected $90\%$ ${\rm CL}_s$ upper limits on
    $\abs{\lambda_\mu}$ for Dirac DM
    with $m_{H^\pm}^{} = m_A^{} = 300~{\rm GeV}$ and $r = 0.1$. The black line shows the coupling that yields the observed DM relic abundance. The direct-detection bound combines the searches
    of \cref{app:dd-portal}.
    }
    \label{fig:portal-sensitivity}
\end{figure}

\Cref{fig:portal-sensitivity} shows the result in the
$(m_\chi^{},\abs{\lambda_\mu})$ plane for $r = 0.1$. For degenerate scalars,
the CMB excludes the thermal value of $\abs{\lambda_\mu}$ below
$m_\chi^{} \simeq 10~{\rm GeV}$~\cite{Okawa:2020jea}.
With a light $H$, annihilation into neutrinos lowers the
thermal value, so the $\mu^+\mu^-$ rate stays below the CMB bound over the
entire range. The thermal value grows with $m_\chi^{}$ because, at fixed
$r$, a heavier $H$ suppresses the annihilation into neutrinos.
In DM--nucleus scattering, the $Z$ penguin dominates $b_{\chi,T}^{\rm
            eff}$ at low masses with a sign opposite to $b_\chi$, so $b_{\chi,T}^{\rm
            eff}$ vanishes at a target-dependent DM mass, about $7~{\rm GeV}$ for the
light constituents of olivine and $9~{\rm GeV}$ for xenon. These
cancellations produce the peaks of the projected limits and of the xenon
limits. Only the $100~{\rm g}$ ($1~{\rm nm}$) configuration reaches the thermal
value, except near the olivine cancellation,
and above $m_\chi^{} \simeq 10~{\rm GeV}$ the thermal value is excluded by LZ~\cite{LZ:2024zvo}.

\begin{figure}[t]
    \centering
    \includegraphics[width=0.9\columnwidth]{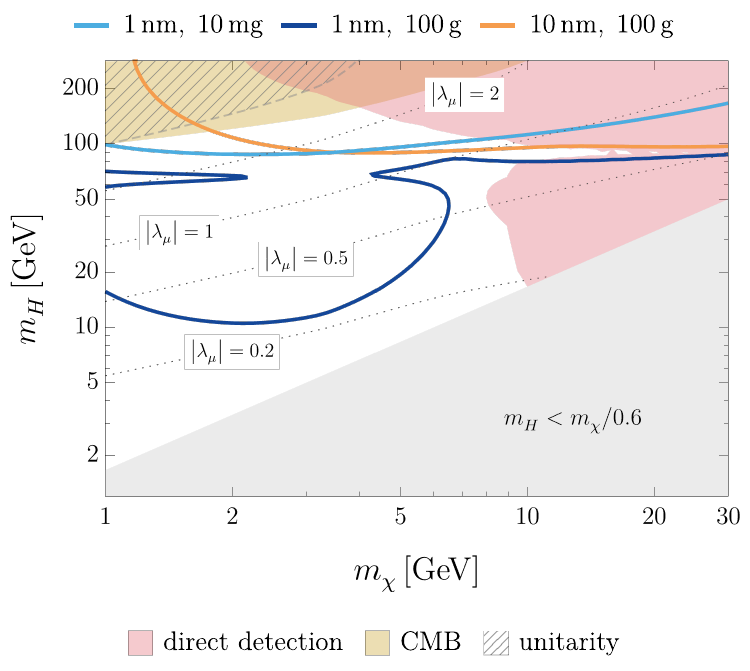}
    \caption{Dirac DM in the $(m_\chi^{},m_H^{})$ plane for
    $m_{H^\pm}^{} = m_A^{} = 300~{\rm GeV}$, with $\abs{\lambda_\mu}$ fixed by the
    relic abundance (dotted contours). The lines bound the regions reached by
    the three configurations. The gray region ($r > 0.6$) is not scanned.}
    \label{fig:portal-plane}
\end{figure}

The reach depends strongly on $m_H^{}$, which sets both the thermal value
of $\abs{\lambda_\mu}$ and the size of the $Z$ penguin.
\Cref{fig:portal-plane} therefore shows the $(m_\chi^{},m_H^{})$ plane,
with $\abs{\lambda_\mu}$ fixed at every point by the relic abundance. Each
mineral configuration reaches the thermal value above its line, where the
thermal value is large (dotted contours) and the photon penguin dominates
$b_{\chi,T}^{\rm eff}$. A lighter $H$ lowers the thermal value but
enhances the $Z$ penguin, which first cancels the photon contribution in
olivine and then dominates with the opposite sign. For the $100~{\rm g}$
($1~{\rm nm}$) configuration (dark blue), this enhanced $Z$ penguin
compensates for the smaller thermal value inside the closed curve, which
closes where the thermal value becomes too small. The narrow gap between
the closed curve and the upper dark blue line is where the two penguins
cancel. The $10~{\rm mg}$ (light blue) and $100~{\rm g}$ ($10~{\rm nm}$,
orange) configurations reach the thermal value only above their lines, for
$m_H^{} \gtrsim 90~{\rm GeV}$. Excluding the regions ruled out by current
direct-detection searches, the CMB and perturbative unitarity, the
$100~{\rm g}$ ($1~{\rm nm}$) configuration probes thermal Dirac DM for $1
\lesssim m_\chi^{}/{\rm GeV} \lesssim 10$ and $10 \lesssim m_H^{}/{\rm
GeV} \lesssim 150$, with a narrow band extending to $m_\chi^{} \simeq
30~{\rm GeV}$. Direct-detection searches exclude the plane above
$m_\chi^{} \simeq 10~{\rm GeV}$, and down to lower masses for the heaviest
$H$, where the low-mass xenon analyses~\cite{XENON:2024hup,
PandaX:2024qfu, PandaX:2022xqx} are most sensitive.

\section{Conclusions}

\label{sec:summary}

We have studied the sensitivity of paleo-detectors to the electromagnetic
form factors of DM. For $1\mathchar`-{\rm Gyr}$-old olivine, including
neutrino and radiogenic backgrounds, a $100~{\rm g}$ sample read out with
$10~{\rm nm}$ resolution or a $10~{\rm mg}$ sample read out with $1~{\rm
nm}$ resolution improves the limits on the charge radius, the magnetic and
electric dipole moments and the anapole moment beyond current
direct-detection searches below $m_\chi^{} \simeq 6$--$9~{\rm GeV}$,
depending on the form factor. A $100~{\rm g}$ sample read out with $1~{\rm
nm}$ resolution would extend this to $9$--$15~{\rm GeV}$ and improve on
the coupling by about two orders of magnitude at a few GeV. For the
anapole, LEP already excludes this region, provided the hypercharge
effective theory holds at collider energies.

To connect these limits to a thermal model, we have considered a
muon-portal model with $m_{H^\pm}^{} = m_A^{} = 300~{\rm GeV}$ and a light
neutral scalar $H$, which evades the CMB bound on thermal Dirac DM below
$10~{\rm GeV}$~\cite{Okawa:2020jea}. The photon and $Z$ penguin
contributions to DM-nucleus scattering interfere destructively, so the
effective charge radius vanishes at a target-dependent DM mass, about
$7~{\rm GeV}$ in olivine and $9~{\rm GeV}$ in xenon for $r = 0.1$. The
$100~{\rm g}$ ($1~{\rm nm}$) configuration can test the thermal target for
$1 \lesssim m_\chi^{}/{\rm GeV} \lesssim 10$ and $10 \lesssim m_H^{}/{\rm
GeV} \lesssim 150$, a region allowed by current direct-detection searches,
the CMB and perturbative unitarity. The other two configurations reach the
thermal target only for $m_H^{} \gtrsim 90~{\rm GeV}$.

\section*{Acknowledgments}
We would like to thank Audrey Fung for helpful discussions on the \texttt{SRIM} setup.
This work was partially supported by JSPS KAKENHI Grant Numbers JP23K13097 (K.A.), JP25KJ0401 (K.A.), and JP25K17401 (S.O.).
This work was supported by the
Sasakawa Scientific Research Grant from the Japan Science Society (R.S.).
The work of S.O. is also supported by an appointment to the JRG Program at
the APCTP through the Science and Technology Promotion Fund and Lottery
Fund of the Korean Government and by the Korean Local Governments --
Gyeongsangbuk-do Province and Pohang City. S.O. and R.S. also appreciate
the generous support from the APCTP internship program.

\appendix
\crefalias{section}{appendix}
\crefalias{subsection}{appendix}

\section{Track-response simulation and reconstruction}
\label{app:track-response}

\subsection{Simulation setup}

We calculate the conditional distribution of reconstructed damage-track
length for nuclear recoils in the olivine of \cref{sec:paleo-detection},
simulated as a layer of thickness $1~\mu{\rm m}$. The SRIM material
parameters used in the simulations are listed in
\cref{tab:srim-material-parameters}, where $E_d^{}$ is the displacement
energy, $E_{\rm lat}$ is the lattice-binding energy, and $E_{\rm surf}$ is
the surface-binding energy.

\begin{table}[t]
    \centering
    \setlength{\tabcolsep}{0.7em}
    \renewcommand{\arraystretch}{1.2}
    \begin{tabular}{lcccc}
        \toprule
        \multirow{2}{*}{Element} & Stoichiometric & $E_d^{}$     & $E_{\rm lat}^{}$ & $E_{\rm surf}^{}$ \\
                                 & coefficient    & [${\rm eV}$] & [${\rm eV}$]     & [${\rm eV}$]      \\
        \midrule
        Mg                       & $1.8$          & $25$         & $3$              & $1.54$            \\
        Fe                       & $0.2$          & $25$         & $3$              & $4.34$            \\
        Si                       & $1.0$          & $15$         & $2$              & $4.70$            \\
        O                        & $4.0$          & $28$         & $3$              & $2.00$            \\
        \bottomrule
    \end{tabular}
    \caption{Olivine composition and SRIM material parameters used in the simulations.}
    \label{tab:srim-material-parameters}
\end{table}

For each of the four recoil species, the grid contains $N_{E_R}^{} = 55$
logarithmically spaced recoil energies between $E_{R,\min} = 0.05~{\rm
keV}$ and $E_{R,\max} = 500~{\rm keV}$, given by
\begin{equation}
    E_{R,k}^{} = E_{R,\min}\qty(\frac{E_{R,\max}}{E_{R,\min}})^{k/(N_{E_R}^{}-1)} \,,
\end{equation}
with $k = 0, \ldots, N_{E_R}^{} - 1$, resulting in $220$ independent SRIM runs with $N_{T,{\rm sim}}(E_R) = 40000$ incident ions each.

We reconstruct damage tracks from the \texttt{COLLISON.txt} output of each
simulation. SRIM records one row for each tabulated collision that
produces displacement damage, with the rows grouped according to the
incident-ion number. For a given simulated incident ion, we denote the
ordered set of three-dimensional collision sites by
\begin{equation}
    \mathcal{X} = \qty{\vb{x}_0^{}, \vb{x}_1^{}, \ldots, \vb{x}_{N_{\rm coll}^{} - 1}^{}},
    ~ \text{with} ~
    \vb{x}_i^{} = \qty(x_i^{}, y_i^{}, z_i^{}),
\end{equation}
where $N_{\rm coll}^{}$ is the number of recorded collision sites for that ion.

\subsection{Track reconstruction}

To calculate the conditional track-length distribution $\mathcal{P}_T^{}
\qty(x \mid E_R^{})$ appearing in \cref{eq:dRdx}, we must reconstruct a
track from the simulated collision sites. The reconstructed track length
$x$ depends on the spatial resolution of the measurement. For example, a
measurement with $\sigma_x^{} \sim 10~{\rm nm}$ may yield a shorter
reconstructed track than one with $\sigma_x^{} \sim 1~{\rm nm}$.

We use the B\'ezier-curve prescription~\cite{Fung:2025cub}. A degree-$n$
B\'ezier curve is defined as
\begin{equation}
    \begin{split}
        \vb{B}_n^{} (t) & = \sum \limits_{j=0}^n b_{j,n}^{}(t) \,\vb{P}_j^{}\,,
        \\
        b_{j,n}^{}(t)   & = \mqty(n                                             \\ j) t^j \qty(1 - t)^{n - j}\,,
    \end{split}
    \label{eq:Beizer-curve}
\end{equation}
where $0 \le t \le 1$, $\vb{P}_j^{}$ is the $j$th control point, and $b_{j,n}^{}(t)$ is a Bernstein polynomial. The $N_{\rm coll}^{}$ collision sites are assigned uniformly spaced parameters
\begin{equation}
    t_i^{} = \frac{i}{N_{\rm coll}^{} - 1}, \qquad i = 0, \ldots, N_{\rm coll}^{} - 1,
\end{equation}
where $t = 0$ corresponds to the first collision site.
Evaluating the Bernstein polynomials at the assigned parameters $t_i$, we
determine the $n + 1$ control points $\vb{P}_j$ using the Moore--Penrose
pseudoinverse of the design matrix $b_{j,n}^{}(t_i^{})$. We then fix the
first and last control points to the corresponding collision sites,
ensuring that the fitted curve has the same endpoints as the track.
Starting with $n = 1$, we increase the degree until every fitted point
lies within the prescribed spatial resolution of its collision site,
\begin{equation}
    \norm{\vb{B}_n(t_i^{}) - \vb{x}_i^{}} \le \sigma_x^{},
    \quad
    \forall \quad
    i = 0,\ldots,N_{\rm coll}^{} - 1,
\end{equation}
with $\sigma_x^{} = 1~{\rm nm}$ or $10~{\rm nm}$. The reconstructed length is then given by the polyline length of the $N_{\rm coll}^{}$ fitted points,
\begin{equation}
    x = \sum\limits_{i=0}^{N_{\rm coll}^{}-2} \norm{\vb{B}_n(t_{i +1}^{}) - \vb{B}_n(t_{i}^{})} \,.
\end{equation}

\subsection{Response estimation and smoothing}

\begin{figure*}[t]
    \centering
    \includegraphics[width=0.95\textwidth]{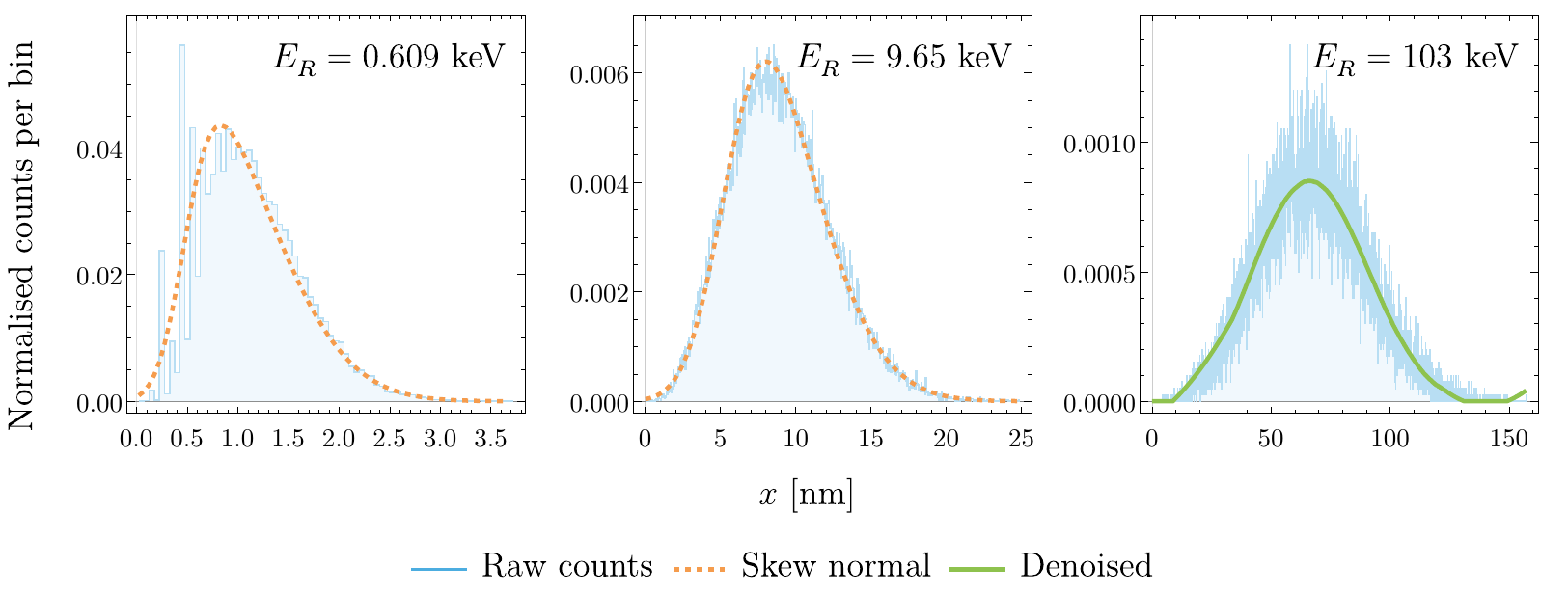}
    \caption{Illustrative fixed-energy track responses for Fe recoils
    in olivine at $\sigma_x^{} = 1~{\rm nm}$.
    Blue histograms give the normalized counts per bin;
    orange and green curves show the skew-normal and the denoised
    (Savitzky--Golay filtered) responses, respectively, multiplied by the bin widths.}
    \label{fig:fe-response-1nm}
\end{figure*}

We estimate the conditional response $\mathcal{P}_T(x\mid E_R)$ from the
ensemble of simulated tracks by grouping their reconstructed lengths into
bins at fixed recoil species, recoil energy $E_R$, and spatial resolution
$\sigma_x^{}$. The fraction of tracks in a given bin estimates the
probability that a formed track has a length in that interval, as shown in
the histograms of \cref{fig:fe-response-1nm}. The histogram height is
given by
\begin{equation}
    \text{Normalized counts in bin }j
    = \frac{N_{T,{\rm track},j}(E_R)}
    {N_{T,{\rm track}}(E_R)},
    \label{eq:track-bin-probability}
\end{equation}
where $N_{T,{\rm track},j}(E_R)$ is the number of track-forming histories
whose reconstructed track lengths fall in the $j$th bin, with edges
$x_j^{}$ and $x_{j+1}^{}$ and width $\Delta x_j^{} = x_{j+1}^{} - x_j^{}$.
The conditional probability density in \cref{eq:dRdx} is then obtained as
\begin{equation}
    \mathcal{P}_T(x\mid E_R) \simeq
    \frac{N_{T,{\rm track},j}(E_R)}
    {N_{T,{\rm track}}(E_R)\,\Delta x_j^{}}\,,
    \label{eq:track-bin-density}
\end{equation}
where $x_j^{} \leq x < x_{j+1}^{}$.

In the analysis, we replace this histogram by a smoothed response. For
$E_R^{} < 40~{\rm keV}$, the smooth response is described by a skew-normal
distribution. At high energies, where the response departs from the
skew-normal form, we use energy-dependent Savitzky--Golay filtering to
smooth the response. For the skew-normal fit, we obtain the probability in
each bin from the difference of the fitted cumulative distribution at its
two edges and renormalize over the tabulated track-length interval. For
the filtered response, negative bin densities are clipped to zero, and the
result is renormalized so that the sum of the bin densities multiplied by
their widths is unity.

The low-energy panel in \cref{fig:fe-response-1nm} illustrates the
discrete peaks that arise when recoils produce only a few displacement
sites. With the spatial resolution set to $\sigma_x^{} = 1~{\rm nm}$,
these tracks are reconstructed predominantly as straight lines, and their
lengths cluster around a few characteristic values.

\begin{figure}[t]
    \centering
    \includegraphics[width=0.8\columnwidth]{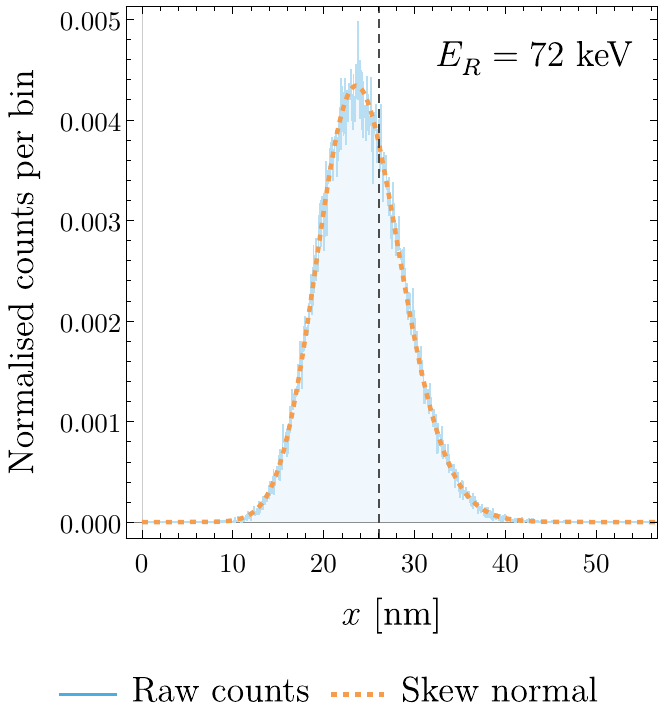}
    \caption{Illustrative fixed-energy track response for the
    $72~{\rm keV}$ $^{234}{\rm Th}$ recoil in olivine at $\sigma_x^{} = 1~{\rm nm}$,
    obtained from $10^5$ \texttt{TRIM} histories.
    The blue histogram gives the normalized counts per bin;
    the orange curve shows the skew-normal response multiplied by the bin widths.
    The black dashed line marks the stopping-power length
    $x_{\rm Th}^{} \simeq 26.1~{\rm nm}$.}
    \label{fig:Th-response-1nm}
\end{figure}

We treat the $^{234}{\rm Th}$ recoil of the radiogenic background in the
same way. Although its energy lies above $40~{\rm keV}$, the heavy, slow
ion deflects little, and its track lengths form a single peak
(\cref{fig:Th-response-1nm}). We therefore describe its response with the
skew-normal fit, since the Savitzky--Golay windows used for the light
recoils at this energy are wider than the peak.

\section{Lepton-portal loop functions and annihilation rates}
\label{app:portal-matching}

The photon-penguin loop functions~\cite{Ibarra:2015fqa, Kawamura:2020qxo}
in \cref{eq:lepton-portal-matching}, normalized to the operators of
\cref{eq:Lint_Dirac}, are
\begin{align}
     & \hat{b}_\chi(\xi,\epsilon) = -\frac{1}{24}\Biggl\{(8\xi - 8\epsilon + 1)\log\qty(\frac{\epsilon}{\xi}) \nonumber           \\
     & \quad + 4\qty(4 + \frac{\xi + 3\epsilon - 1}{\Delta})
    + \frac{2}{\Delta^{3/2}}\bigl[8\Delta^2 + (9\xi + 7\epsilon - 5)\Delta \nonumber                                              \\
     & \quad - 4\epsilon(3\xi + \epsilon - 1)\bigr]\tanh^{-1}\qty(\frac{\Delta^{1/2}}{\xi + \epsilon - 1})\Biggr\} \,,            \\
     & \hat{\mu}_\chi^{}(\xi,\epsilon) = -\frac{1}{2}\Biggl[\frac{\epsilon - \xi}{2}\log\qty(\frac{\epsilon}{\xi}) - 1 \nonumber  \\
     & \quad - \frac{\Delta + \xi + \epsilon - 1}{\Delta^{1/2}}\tanh^{-1}\qty(\frac{\Delta^{1/2}}{\xi + \epsilon - 1})\Biggr] \,, \\
     & \hat{a}_\chi^{}(\xi,\epsilon) = -\frac{1}{12}\Biggl[\frac{3}{2}\log\qty(\frac{\epsilon}{\xi}) \nonumber                    \\
     & \quad + \frac{3\xi - 3\epsilon + 1}{\Delta^{1/2}}\tanh^{-1}\qty(\frac{\Delta^{1/2}}{\xi + \epsilon - 1})\Biggr] \,,
\end{align}
with $\Delta = \xi^2 + \epsilon^2 + 1 - 2(\xi + \epsilon + \xi\epsilon)$,
where we write $\epsilon$ for $\epsilon_\ell^{}$.

Besides the muon channel of \cref{eq:portal-annihilation-mumu}, DM
annihilates into muon neutrinos. At leading order in the relative
velocity,
\begin{align}
    \MoveEqLeft[1]
    \sigma v(\chi\bar\chi \to \nu_\mu\bar\nu_\mu)  \nonumber            \\
     & = \frac{\abs{\lambda_\mu}^4 m_\chi^2}{128\pi}
    \qty(\frac{1}{m_\chi^2 + m_H^2} + \frac{1}{m_\chi^2 + m_A^2})^2 \,, \\
    \MoveEqLeft[1]
    \sigma v(\chi\chi \to \nu_\mu\nu_\mu) \nonumber                     \\
     & = \frac{\abs{\lambda_\mu}^4 m_\chi^2}{128\pi}
    \qty(\frac{1}{m_\chi^2 + m_H^2} - \frac{1}{m_\chi^2 + m_A^2})^2 \,,
    \label{eq:portal-annihilation}
\end{align}
and the conjugate process $\bar\chi\bar\chi \to \bar\nu_\mu\bar\nu_\mu$ has
the same rate as $\chi\chi \to \nu_\mu\nu_\mu$. The lepton-number-violating
channels exist only because $\lambda_5$ splits $H$ and $A$. For
$m_H^{} \ll m_A^{}$, each becomes as large as
$\chi\bar\chi \to \nu_\mu\bar\nu_\mu$.

\section{Direct-detection constraints}
\label{app:lz-recast}

To compare the mineral projections with existing experimental constraints
in the same coupling conventions, we use the first LZ
search~\cite{LZ:2022lsv} through the electromagnetic-interaction
event-rate matrices~\cite{Ibarra:2024mpq}, which include the exposure, the
acceptance and the selection of events in the lower half of the
nuclear-recoil band. We identify their charge-radius, magnetic-dipole,
electric-dipole, and anapole coefficients with $b_\chi$, $\mu_\chi^{}$,
$d_\chi$, and $a_\chi^{}$, respectively. For each $c \in
\{b_\chi,\mu_\chi^{},d_\chi,a_\chi^{}\}$, with all other electromagnetic
couplings set to zero, the predicted accepted count is
\begin{equation}
    N_{\rm ev}(m_\chi^{},c)
    = K_c(m_\chi^{})\abs{c}^2,
    \label{eq:lz-event-count}
\end{equation}
where $K_c$ is the corresponding diagonal event coefficient in the
published matrices.

Following the zero-event counting prescription for this restricted
selection, the Poisson upper count at $90\%$ confidence is $N_{90} =
-\ln(0.1) \simeq 2.30$. Solving \cref{eq:lz-event-count} gives
\begin{equation}
    c^{90}(m_\chi^{})
    = \sqrt{\frac{N_{90}}{K_c(m_\chi^{})}} \,.
    \label{eq:lz-recast-limit}
\end{equation}

The same matrices are available for XENON1T~\cite{XENON:2018voc}, its
analysis of ionization from the recoiling atom (Migdal
effect)~\cite{XENON:2019zpr}, the two PICO-60 runs~\cite{PICO:2019vsc} and
the ionization-only DarkSide-50 search~\cite{DarkSide:2018bpj}. We apply
\cref{eq:lz-recast-limit} with the effective upper counts of the original
recasts~\cite{Ibarra:2024mpq}, keeping the stronger PICO-60 run. For
DarkSide-50 we use a nine-bin Gaussian likelihood with the published
backgrounds. The first PandaX-4T limits~\cite{PandaX:2023toi} are
digitized from the same recasts~\cite{Ibarra:2024mpq}.

\subsection{Rescaling of spin-independent limits}
\label{app:dd-si-rescaling}

LZ~2024~\cite{LZ:2024zvo}, XENONnT~\cite{XENON:2023cxc, XENON:2024hup,
XENON:2025vwd}, PandaX-4T~\cite{PandaX:2024qfu, PandaX:2022xqx},
DarkSide-50~2022~\cite{DarkSide-50:2022qzh} and
CRESST-III~\cite{CRESST:2019jnq} report limits on the spin-independent
DM--nucleon cross section $\sigma_n^{\rm SI}$ only, which we take from a
public compilation~\cite{OHare:DirectDetectionPlots}. Equating the
differential rate of the $b_\chi$ term in \cref{eq:diff_xsec} with the
spin-independent one on a target nucleus $T$ gives
\begin{equation}
    b_\chi^{90}(m_\chi^{}) = \frac{A_T}{Z_T}
    \sqrt{\frac{\sigma_n^{{\rm SI},90}(m_\chi^{})}{4\alpha\,\mu_n^2}} \,,
    \label{eq:b-from-si}
\end{equation}
with $\mu_n$ the DM--nucleon reduced mass. We use isotope-averaged mass
numbers for xenon and argon, and $A_T/Z_T = 2$ for CaWO$_4$, which holds
for the oxygen and calcium recoils that dominate at low mass. Neglecting
tungsten makes the rescaled CRESST-III limit slightly too strong. Applied
to the spin-independent limits of the first LZ search~\cite{LZ:2022lsv}
and of XENON1T~\cite{XENON:2018voc}, \cref{eq:b-from-si} reproduces the
charge-radius limits from the matrices to within $30\%$ at
$10$--$20~{\rm GeV}$ and within a factor of $1.5$ at $1~{\rm TeV}$. The dipole and
anapole interactions produce different recoil spectra, so we multiply
\cref{eq:b-from-si} by the ratio $c^{90}/b_\chi^{90}$ of the matrix limits
of a search with the same target, the first LZ search for xenon and
DarkSide-50 for argon. The ratio is approximate near the thresholds of
the dedicated low-mass analyses. Since no matrix exists for the
CRESST-III target, we rescale its limit for $b_\chi$ only. All limits keep
the halo parameters of their sources, which differ slightly from ours and
mainly shift the lowest mass each search reaches.

\subsection{Combination for the lepton-portal model}
\label{app:dd-portal}

In the lepton-portal model the charge radius, magnetic dipole and anapole
are induced together, and the $Z$ penguin enters through $b_{\chi,T}^{\rm
eff}$ of \cref{eq:portal-effective-radius}, evaluated for the nuclei of
each search (xenon, argon, fluorine, and oxygen and calcium for
CRESST-III). Since all couplings scale as $\abs{\lambda_\mu}^2$, the
predicted count scales as $\abs{\lambda_\mu}^4$. For the searches with
published event-rate matrices we compute the count with the full matrices,
including the interference between $b_{\chi,T}^{\rm eff}$ and
$\mu_\chi^{}$. For the others, we use $N_{\rm ev}/N_{90} =
\sum_c\qty(c/c^{90})^2$ over the single-coupling limits of
\cref{app:dd-si-rescaling}, neglecting interference. For the first LZ
search this agrees with the full matrix calculation to within $4\%$ in
$\abs{\lambda_\mu}$. The bound shown in
\cref{fig:portal-sensitivity,fig:portal-plane} is the strongest
single-search bound at each mass.

\bibliographystyle{apsrev4-2}
\bibliography{references}

@article{Alguero:2023zol,
	author = {Alguero, G. and Belanger, G. and Boudjema, F. and Chakraborti, S. and Goudelis, A. and Kraml, S. and Mjallal, A. and Pukhov, A.},
	title = {{micrOMEGAs 6.0: N-component dark matter}},
	eprint = {2312.14894},
	archiveprefix = {arXiv},
	primaryclass = {hep-ph},
	doi = {10.1016/j.cpc.2024.109133},
	journal = {Comput. Phys. Commun.},
	volume = {299},
	pages = {109133},
	year = {2024}
}

@article{Bai:2014osa,
	author = {Bai, Yang and Berger, Joshua},
	title = {{Lepton Portal Dark Matter}},
	eprint = {1402.6696},
	archiveprefix = {arXiv},
	primaryclass = {hep-ph},
	reportnumber = {SLAC-PUB-15912},
	doi = {10.1007/JHEP08(2014)153},
	journal = {JHEP},
	volume = {2014},
	number = {08},
	pages = {153},
	year = {2014}
}

@misc{Banks:2010eh,
	author = {Banks, Tom and Fortin, Jean-Francois and Thomas, Scott},
	title = {{Direct Detection of Dark Matter Electromagnetic Dipole Moments}},
	eprint = {1007.5515},
	archiveprefix = {arXiv},
	primaryclass = {hep-ph},
	reportnumber = {RUNHETC-2010-19, SCIPP-10-14, UCSD-PTH-10-06},
	month = {7},
	year = {2010}
}

@article{Barbieri:2006dq,
	author = {Barbieri, Riccardo and Hall, Lawrence J. and Rychkov, Vyacheslav S.},
	title = {{Improved naturalness with a heavy Higgs: An Alternative road to LHC physics}},
	eprint = {hep-ph/0603188},
	archiveprefix = {arXiv},
	reportnumber = {UCB-PTH-06-04, LBNL-59894},
	doi = {10.1103/PhysRevD.74.015007},
	journal = {Phys. Rev. D},
	volume = {74},
	pages = {015007},
	year = {2006}
}

@article{Barger:2010gv,
	author = {Barger, Vernon and Keung, Wai-Yee and Marfatia, Danny},
	title = {{Electromagnetic properties of dark matter: Dipole moments and charge form factor}},
	eprint = {1007.4345},
	archiveprefix = {arXiv},
	primaryclass = {hep-ph},
	doi = {10.1016/j.physletb.2010.12.008},
	journal = {Phys. Lett. B},
	volume = {696},
	pages = {74--78},
	year = {2011}
}

@article{Baum:2018tfw,
	author = {Baum, Sebastian and Drukier, Andrzej K. and Freese, Katherine and G{\'o}rski, Maciej and Stengel, Patrick},
	title = {{Searching for Dark Matter with Paleo-Detectors}},
	eprint = {1806.05991},
	archiveprefix = {arXiv},
	primaryclass = {astro-ph.CO},
	reportnumber = {NORDITA-2018-043, LCTP-18-15},
	doi = {10.1016/j.physletb.2020.135325},
	journal = {Phys. Lett. B},
	volume = {803},
	pages = {135325},
	year = {2020}
}

@article{Baum:2021jak,
	author = {Baum, Sebastian and Edwards, Thomas D. P. and Freese, Katherine and Stengel, Patrick},
	title = {{New Projections for Dark Matter Searches with Paleo-Detectors}},
	eprint = {2106.06559},
	archiveprefix = {arXiv},
	primaryclass = {astro-ph.CO},
	doi = {10.3390/instruments5020021},
	journal = {Instruments},
	volume = {5},
	number = {2},
	pages = {21},
	year = {2021}
}

@article{Baum:2023cct,
	author = {Baum, Sebastian and others},
	title = {{Mineral detection of neutrinos and dark matter. A whitepaper}},
	eprint = {2301.07118},
	archiveprefix = {arXiv},
	primaryclass = {astro-ph.IM},
	reportnumber = {FERMILAB-PUB-23-501-SQMS-V},
	doi = {10.1016/j.dark.2023.101245},
	journal = {Phys. Dark Univ.},
	volume = {41},
	pages = {101245},
	year = {2023}
}

@inproceedings{Baum:2024eyr,
	author = {Baum, Sebastian and others},
	title = {{Mineral Detection of Neutrinos and Dark Matter 2024. Proceedings}},
	eprint = {2405.01626},
	archiveprefix = {arXiv},
	primaryclass = {astro-ph.CO},
	month = {5},
	year = {2024}
}

@article{Bertone:2004pz,
	author = {Bertone, Gianfranco and Hooper, Dan and Silk, Joseph},
	title = {{Particle dark matter: Evidence, candidates and constraints}},
	eprint = {hep-ph/0404175},
	archiveprefix = {arXiv},
	reportnumber = {FERMILAB-PUB-04-047-A},
	doi = {10.1016/j.physrep.2004.08.031},
	journal = {Phys. Rept.},
	volume = {405},
	pages = {279--390},
	year = {2005}
}

@article{Bose:2023yll,
	author = {Bose, Debajit and Chowdhury, Debtosh and Mondal, Poulami and Ray, Tirtha Sankar},
	title = {{Troubles mounting for multipolar dark matter}},
	eprint = {2312.05131},
	archiveprefix = {arXiv},
	primaryclass = {hep-ph},
	doi = {10.1007/JHEP06(2024)014},
	journal = {JHEP},
	volume = {2024},
	number = {06},
	pages = {014},
	year = {2024}
}

@article{CRESST:2019jnq,
	author = {Abdelhameed, A. H. and others},
	collaboration = {CRESST},
	title = {{First results from the CRESST-III low-mass dark matter program}},
	eprint = {1904.00498},
	archiveprefix = {arXiv},
	primaryclass = {astro-ph.CO},
	doi = {10.1103/PhysRevD.100.102002},
	journal = {Phys. Rev. D},
	volume = {100},
	number = {10},
	pages = {102002},
	year = {2019}
}

@article{Chang:2013oia,
	author = {Chang, Spencer and Edezhath, Ralph and Hutchinson, Jeffrey and Luty, Markus},
	title = {{Effective WIMPs}},
	eprint = {1307.8120},
	archiveprefix = {arXiv},
	primaryclass = {hep-ph},
	doi = {10.1103/PhysRevD.89.015011},
	journal = {Phys. Rev. D},
	volume = {89},
	number = {1},
	pages = {015011},
	year = {2014}
}

@article{Chu:2018qrm,
	author = {Chu, Xiaoyong and Pradler, Josef and Semmelrock, Lukas},
	title = {{Light dark states with electromagnetic form factors}},
	eprint = {1811.04095},
	archiveprefix = {arXiv},
	primaryclass = {hep-ph},
	doi = {10.1103/PhysRevD.99.015040},
	journal = {Phys. Rev. D},
	volume = {99},
	number = {1},
	pages = {015040},
	year = {2019}
}

@article{Chu:2019rok,
	author = {Chu, Xiaoyong and Kuo, Jui-Lin and Pradler, Josef and Semmelrock, Lukas},
	title = {{Stellar probes of dark sector-photon interactions}},
	eprint = {1908.00553},
	archiveprefix = {arXiv},
	primaryclass = {hep-ph},
	doi = {10.1103/PhysRevD.100.083002},
	journal = {Phys. Rev. D},
	volume = {100},
	number = {8},
	pages = {083002},
	year = {2019}
}

@article{DarkSide-50:2022qzh,
	author = {Agnes, P. and others},
	collaboration = {DarkSide-50},
	title = {{Search for low-mass dark matter WIMPs with 12~ton-day exposure of DarkSide-50}},
	eprint = {2207.11966},
	archiveprefix = {arXiv},
	primaryclass = {hep-ex},
	reportnumber = {FERMILAB-PUB-22-589-ND-PPD-SCD},
	doi = {10.1103/PhysRevD.107.063001},
	journal = {Phys. Rev. D},
	volume = {107},
	number = {6},
	pages = {063001},
	year = {2023}
}

@article{DarkSide:2018bpj,
	author = {Agnes, P. and others},
	collaboration = {DarkSide},
	title = {{Low-Mass Dark Matter Search with the DarkSide-50 Experiment}},
	eprint = {1802.06994},
	archiveprefix = {arXiv},
	primaryclass = {astro-ph.HE},
	reportnumber = {FERMILAB-PUB-18-048-AE-E-PPD},
	doi = {10.1103/PhysRevLett.121.081307},
	journal = {Phys. Rev. Lett.},
	volume = {121},
	number = {8},
	pages = {081307},
	year = {2018}
}

@article{DelNobile:2014eta,
	author = {Del Nobile, Eugenio and Gelmini, Graciela B. and Gondolo, Paolo and Huh, Ji-Haeng},
	title = {{Direct detection of Light Anapole and Magnetic Dipole DM}},
	eprint = {1401.4508},
	archiveprefix = {arXiv},
	primaryclass = {hep-ph},
	doi = {10.1088/1475-7516/2014/06/002},
	journal = {JCAP},
	volume = {2014},
	number = {06},
	pages = {002},
	year = {2014}
}

@article{Drukier:2018pdy,
	author = {Drukier, Andrzej K. and Baum, Sebastian and Freese, Katherine and G{\'o}rski, Maciej and Stengel, Patrick},
	title = {{Paleo-detectors: Searching for Dark Matter with Ancient Minerals}},
	eprint = {1811.06844},
	archiveprefix = {arXiv},
	primaryclass = {astro-ph.CO},
	reportnumber = {NORDITA-2018-117, LCTP-18-25},
	doi = {10.1103/PhysRevD.99.043014},
	journal = {Phys. Rev. D},
	volume = {99},
	number = {4},
	pages = {043014},
	year = {2019}
}

@article{Fitzpatrick:2010br,
	author = {Fitzpatrick, A. Liam and Zurek, Kathryn M.},
	title = {{Dark Moments and the DAMA-CoGeNT Puzzle}},
	eprint = {1007.5325},
	archiveprefix = {arXiv},
	primaryclass = {hep-ph},
	reportnumber = {MCTP-10-27},
	doi = {10.1103/PhysRevD.82.075004},
	journal = {Phys. Rev. D},
	volume = {82},
	pages = {075004},
	year = {2010}
}

@techreport{Fleming2015TENDL,
	author = {Fleming, M. and Sublet, J.-C. and Kopecky, J. and Rochman, D. and Koning, A. J.},
	title = {Probing Experimental and Systematic Trends of the Neutron-Induced {TENDL-2014} Nuclear Data Library},
	institution = {UK Atomic Energy Authority},
	number = {UKAEA-R(15)30},
	month = {10},
	year = {2015}
}

@article{Fortin:2011hv,
	author = {Fortin, Jean-Francois and Tait, Tim M. P.},
	title = {{Collider Constraints on Dipole-Interacting Dark Matter}},
	eprint = {1103.3289},
	archiveprefix = {arXiv},
	primaryclass = {hep-ph},
	reportnumber = {UCI-HEP-TR-2011-01, UCSD-PTH-11-04},
	doi = {10.1103/PhysRevD.85.063506},
	journal = {Phys. Rev. D},
	volume = {85},
	pages = {063506},
	year = {2012}
}

@article{Fung:2025cub,
	author = {Fung, Audrey and Lucas, Thalles and Balogh, Levente and Leybourne, Matthew and Vincent, Aaron C.},
	title = {{Refining the sensitivity of new physics searches with ancient minerals}},
	eprint = {2504.08885},
	archiveprefix = {arXiv},
	primaryclass = {hep-ph},
	doi = {10.1103/clvr-mhx5},
	journal = {Phys. Rev. D},
	volume = {112},
	number = {4},
	pages = {043040},
	year = {2025}
}

@article{Goldberg:1986nk,
	author = {Goldberg, Haim and Hall, Lawrence J.},
	editor = {Tran Thanh Van, J.},
	title = {{A New Candidate for Dark Matter}},
	reportnumber = {HUTP-86/A029},
	doi = {10.1016/0370-2693(86)90731-8},
	journal = {Phys. Lett. B},
	volume = {174},
	pages = {151},
	year = {1986}
}

@article{Hambye:2021xvd,
	author = {Hambye, Thomas and Xu, Xun-Jie},
	title = {{Dark matter electromagnetic dipoles: the WIMP expectation}},
	eprint = {2106.01403},
	archiveprefix = {arXiv},
	primaryclass = {hep-ph},
	doi = {10.1007/JHEP11(2021)156},
	journal = {JHEP},
	volume = {2021},
	number = {11},
	pages = {156},
	year = {2021}
}

@article{Helm:1956zz,
	author = {Helm, Richard H.},
	title = {{Inelastic and Elastic Scattering of 187-Mev Electrons from Selected Even-Even Nuclei}},
	doi = {10.1103/PhysRev.104.1466},
	journal = {Phys. Rev.},
	volume = {104},
	pages = {1466--1475},
	year = {1956}
}

@article{Higuchi:2023kbt,
	author = {Higuchi, Ryo and Iguro, Syuhei and Okawa, Shohei and Omura, Yuji},
	title = {{Light mass window of inert doublet dark matter with lepton portal interaction}},
	eprint = {2310.13685},
	archiveprefix = {arXiv},
	primaryclass = {hep-ph},
	reportnumber = {P3H-23-073, TTP23-047},
	doi = {10.1103/PhysRevD.109.075007},
	journal = {Phys. Rev. D},
	volume = {109},
	number = {7},
	pages = {075007},
	year = {2024}
}

@inproceedings{Hirose:2025jht,
	author = {Hirose, Shigenobu and others},
	title = {{Mineral Detection of Neutrinos and Dark Matter 2025 Proceedings}},
	eprint = {2508.20482},
	archiveprefix = {arXiv},
	primaryclass = {physics.ins-det},
	month = {8},
	year = {2025}
}

@article{Hisano:2020qkq,
	author = {Hisano, Junji and Ibarra, Alejandro and Nagai, Ryo},
	title = {{Direct detection of vector dark matter through electromagnetic multipoles}},
	eprint = {2007.03216},
	archiveprefix = {arXiv},
	primaryclass = {hep-ph},
	reportnumber = {IPMU20-0077, TUM-HEP 1269/20},
	doi = {10.1088/1475-7516/2020/10/015},
	journal = {JCAP},
	volume = {2020},
	number = {10},
	pages = {015},
	year = {2020}
}

@article{Ho:2012bg,
	author = {Ho, Chiu Man and Scherrer, Robert J.},
	title = {{Anapole Dark Matter}},
	eprint = {1211.0503},
	archiveprefix = {arXiv},
	primaryclass = {hep-ph},
	doi = {10.1016/j.physletb.2013.04.039},
	journal = {Phys. Lett. B},
	volume = {722},
	pages = {341--346},
	year = {2013}
}

@article{Holdom:1985ag,
	author = {Holdom, Bob},
	title = {{Two U(1)'s and Epsilon Charge Shifts}},
	reportnumber = {UTPT-85-30},
	doi = {10.1016/0370-2693(86)91377-8},
	journal = {Phys. Lett. B},
	volume = {166},
	pages = {196--198},
	year = {1986}
}

@article{Ibarra:2015fqa,
	author = {Ibarra, Alejandro and Wild, Sebastian},
	title = {{Dirac dark matter with a charged mediator: a comprehensive one-loop analysis of the direct detection phenomenology}},
	eprint = {1503.03382},
	archiveprefix = {arXiv},
	primaryclass = {hep-ph},
	doi = {10.1088/1475-7516/2015/05/047},
	journal = {JCAP},
	volume = {2015},
	number = {05},
	pages = {047},
	year = {2015}
}

@article{Ibarra:2024mpq,
	author = {Ibarra, Alejandro and Reichard, Merlin and Tomar, Gaurav},
	title = {{Probing dark matter electromagnetic properties in direct detection experiments}},
	eprint = {2408.15760},
	archiveprefix = {arXiv},
	primaryclass = {hep-ph},
	doi = {10.1088/1475-7516/2025/02/072},
	journal = {JCAP},
	volume = {2025},
	number = {02},
	pages = {072},
	year = {2025}
}

@article{Ibarra:2026otc,
	author = {Ibarra, Alejandro and Reichard, Merlin and Tomar, Gaurav},
	title = {{Celestial probes of dark matter electromagnetic interactions}},
	eprint = {2608.27957},
	archiveprefix = {arXiv},
	primaryclass = {hep-ph},
	doi = {10.1088/1475-7516/2026/11/048},
	journal = {JCAP},
	volume = {2026},
	number = {11},
	pages = {048},
	year = {2026}
}

@article{Iguro:2022tmr,
	author = {Iguro, Syuhei and Okawa, Shohei and Omura, Yuji},
	title = {{Light lepton portal dark matter meets the LHC}},
	eprint = {2208.05487},
	archiveprefix = {arXiv},
	primaryclass = {hep-ph},
	reportnumber = {P3H-22-083, TTP22-052},
	doi = {10.1007/JHEP03(2023)010},
	journal = {JHEP},
	volume = {2023},
	number = {03},
	pages = {010},
	year = {2023}
}

@article{Kang:2018oej,
	author = {Kang, Sunghyun and Scopel, Stefano and Tomar, Gaurav and Yoon, Jong-Hyun and Gondolo, Paolo},
	title = {{Anapole Dark Matter after DAMA/LIBRA-phase2}},
	eprint = {1808.04112},
	archiveprefix = {arXiv},
	primaryclass = {hep-ph},
	doi = {10.1088/1475-7516/2018/11/040},
	journal = {JCAP},
	volume = {2018},
	number = {11},
	pages = {040},
	year = {2018}
}

@article{Kawamura:2020qxo,
	author = {Kawamura, Junichiro and Okawa, Shohei and Omura, Yuji},
	title = {{Current status and muon $g − 2$ explanation of lepton portal dark matter}},
	eprint = {2002.12534},
	archiveprefix = {arXiv},
	primaryclass = {hep-ph},
	doi = {10.1007/JHEP08(2020)042},
	journal = {JHEP},
	volume = {2020},
	number = {08},
	pages = {042},
	year = {2020}
}

@article{Koning:2012zqy,
	author = {Koning, A. J. and Rochman, D.},
	title = {{Modern Nuclear Data Evaluation with the TALYS Code System}},
	doi = {10.1016/j.nds.2012.11.002},
	journal = {Nucl. Data Sheets},
	volume = {113},
	pages = {2841--2934},
	year = {2012}
}

@article{LZ:2022lsv,
	author = {Aalbers, J. and others},
	collaboration = {LZ},
	title = {{First Dark Matter Search Results from the LUX-ZEPLIN (LZ) Experiment}},
	eprint = {2207.03764},
	archiveprefix = {arXiv},
	primaryclass = {hep-ex},
	doi = {10.1103/PhysRevLett.131.041002},
	journal = {Phys. Rev. Lett.},
	volume = {131},
	number = {4},
	pages = {041002},
	year = {2023}
}

@article{LZ:2024zvo,
	author = {Aalbers, J. and others},
	collaboration = {LZ},
	title = {{Dark Matter Search Results from 4.2{\,}{\,}Tonne-Years of Exposure of the LUX-ZEPLIN (LZ) Experiment}},
	eprint = {2410.17036},
	archiveprefix = {arXiv},
	primaryclass = {hep-ex},
	reportnumber = {FERMILAB-PUB-24-0796-V},
	doi = {10.1103/4dyc-z8zf},
	journal = {Phys. Rev. Lett.},
	volume = {135},
	number = {1},
	pages = {011802},
	year = {2025}
}

@article{Lewin:1995rx,
	author = {Lewin, J. D. and Smith, P. F.},
	title = {{Review of mathematics, numerical factors, and corrections for dark matter experiments based on elastic nuclear recoil}},
	reportnumber = {RAL-TR-95-024},
	doi = {10.1016/S0927-6505(96)00047-3},
	journal = {Astropart. Phys.},
	volume = {6},
	pages = {87--112},
	year = {1996}
}

@article{Lundstrom:2008ai,
	author = {Lundstrom, Erik and Gustafsson, Michael and Edsjo, Joakim},
	title = {{The Inert Doublet Model and LEP II Limits}},
	eprint = {0810.3924},
	archiveprefix = {arXiv},
	primaryclass = {hep-ph},
	doi = {10.1103/PhysRevD.79.035013},
	journal = {Phys. Rev. D},
	volume = {79},
	pages = {035013},
	year = {2009}
}

@article{Masso:2009mu,
	author = {Masso, Eduard and Mohanty, Subhendra and Rao, Soumya},
	title = {{Dipolar Dark Matter}},
	eprint = {0906.1979},
	archiveprefix = {arXiv},
	primaryclass = {hep-ph},
	reportnumber = {UAB-FT-663, PRL-TH-AP-09-1},
	doi = {10.1103/PhysRevD.80.036009},
	journal = {Phys. Rev. D},
	volume = {80},
	pages = {036009},
	year = {2009}
}

@misc{OHare:DirectDetectionPlots,
	author = {O'Hare, Ciaran A. J.},
	howpublished = {\url{https://github.com/cajohare/DirectDetectionPlots}, commit 7d669ed},
	title = {{DirectDetectionPlots}},
	year = {2025}
}

@article{Okawa:2020jea,
	author = {Okawa, Shohei and Omura, Yuji},
	title = {{Light mass window of lepton portal dark matter}},
	eprint = {2011.04788},
	archiveprefix = {arXiv},
	primaryclass = {hep-ph},
	doi = {10.1007/JHEP02(2021)231},
	journal = {JHEP},
	volume = {2021},
	number = {02},
	pages = {231},
	year = {2021}
}

@article{Okawa:2025sam,
	author = {Okawa, Shohei and Omura, Yuji and Wu, Keyun},
	title = {{Dirac neutrino and dark matter in left-right symmetric models}},
	eprint = {2510.04549},
	archiveprefix = {arXiv},
	primaryclass = {hep-ph},
	reportnumber = {YITP-25-160},
	doi = {10.1007/JHEP03(2026)039},
	journal = {JHEP},
	volume = {2026},
	number = {03},
	pages = {039},
	year = {2026}
}

@article{PICO:2019vsc,
	author = {Amole, C. and others},
	collaboration = {PICO},
	title = {{Dark Matter Search Results from the Complete Exposure of the PICO-60 C$_3$F$_8$ Bubble Chamber}},
	eprint = {1902.04031},
	archiveprefix = {arXiv},
	primaryclass = {astro-ph.CO},
	reportnumber = {FERMILAB-PUB-19-073-AE-E},
	doi = {10.1103/PhysRevD.100.022001},
	journal = {Phys. Rev. D},
	volume = {100},
	number = {2},
	pages = {022001},
	year = {2019}
}

@article{PandaX:2022xqx,
	author = {Li, Shuaijie and others},
	collaboration = {PandaX},
	title = {{Search for Light Dark Matter with Ionization Signals in the PandaX-4T Experiment}},
	eprint = {2212.10067},
	archiveprefix = {arXiv},
	primaryclass = {hep-ex},
	doi = {10.1103/PhysRevLett.130.261001},
	journal = {Phys. Rev. Lett.},
	volume = {130},
	number = {26},
	pages = {261001},
	year = {2023}
}

@article{PandaX:2023toi,
	author = {Ning, Xuyang and others},
	collaboration = {PandaX},
	title = {{Limits on the luminance of dark matter from xenon recoil data}},
	doi = {10.1038/s41586-023-05982-0},
	journal = {Nature},
	volume = {618},
	number = {7963},
	pages = {47--50},
	year = {2023}
}

@article{PandaX:2024qfu,
	author = {Bo, Zihao and others},
	collaboration = {PandaX},
	title = {{Dark Matter Search Results from 1.54{\,}{\,}Tonne{\textperiodcentered}Year Exposure of PandaX-4T}},
	eprint = {2408.00664},
	archiveprefix = {arXiv},
	primaryclass = {hep-ex},
	doi = {10.1103/PhysRevLett.134.011805},
	journal = {Phys. Rev. Lett.},
	volume = {134},
	number = {1},
	pages = {011805},
	year = {2025}
}

@article{Pierce:2007ut,
	author = {Pierce, Aaron and Thaler, Jesse},
	title = {{Natural Dark Matter from an Unnatural Higgs Boson and New Colored Particles at the TeV Scale}},
	eprint = {hep-ph/0703056},
	archiveprefix = {arXiv},
	reportnumber = {MCTP-07-11},
	doi = {10.1088/1126-6708/2007/08/026},
	journal = {JHEP},
	volume = {2007},
	number = {08},
	pages = {026},
	year = {2007}
}

@article{Planck:2018vyg,
	author = {Aghanim, N. and others},
	collaboration = {Planck},
	title = {{Planck 2018 results. VI. Cosmological parameters}},
	eprint = {1807.06209},
	archiveprefix = {arXiv},
	primaryclass = {astro-ph.CO},
	doi = {10.1051/0004-6361/201833910},
	journal = {Astron. Astrophys.},
	volume = {641},
	pages = {A6},
	year = {2020},
	note = {[Erratum: Astron.Astrophys. 652, C4 (2021)]}
}

@article{Pospelov:2000bq,
	author = {Pospelov, Maxim and ter Veldhuis, Tonnis},
	title = {{Direct and indirect limits on the electromagnetic form-factors of WIMPs}},
	eprint = {hep-ph/0003010},
	archiveprefix = {arXiv},
	reportnumber = {TPI-MINN-00-11, UMN-TH-1845-00},
	doi = {10.1016/S0370-2693(00)00358-0},
	journal = {Phys. Lett. B},
	volume = {480},
	pages = {181--186},
	year = {2000}
}

@article{Rochman2017TENDL,
	author = {Rochman, D. and Koning, A. J. and Sublet, J. Ch. and Fleming, M. and Bauge, E. and Hilaire, S. and Romain, P. and Morillon, B. and Duarte, H. and Goriely, S. and van der Marck, S. C. and Sj{\"o}strand, H. and Pomp, S. and Dzysiuk, N. and Cabellos, O. and Ferroukhi, H. and Vasiliev, A.},
	title = {The {TENDL} Library: Hope, Reality and Future},
	journal = {EPJ Web of Conferences},
	volume = {146},
	pages = {02006},
	year = {2017},
	doi = {10.1051/epjconf/201714602006}
}

@article{Sigurdson:2004zp,
	author = {Sigurdson, Kris and Doran, Michael and Kurylov, Andriy and Caldwell, Robert R. and Kamionkowski, Marc},
	title = {{Dark-matter electric and magnetic dipole moments}},
	eprint = {astro-ph/0406355},
	archiveprefix = {arXiv},
	doi = {10.1103/PhysRevD.70.083501},
	journal = {Phys. Rev. D},
	volume = {70},
	pages = {083501},
	year = {2004},
	note = {[Erratum: Phys.Rev.D 73, 089903 (2006)]}
}

@article{Slatyer:2015jla,
	author = {Slatyer, Tracy R.},
	title = {{Indirect dark matter signatures in the cosmic dark ages. I. Generalizing the bound on s-wave dark matter annihilation from Planck results}},
	eprint = {1506.03811},
	archiveprefix = {arXiv},
	primaryclass = {hep-ph},
	reportnumber = {MIT-CTP-4682},
	doi = {10.1103/PhysRevD.93.023527},
	journal = {Phys. Rev. D},
	volume = {93},
	number = {2},
	pages = {023527},
	year = {2016}
}

@article{Snowden-Ifft:1995zgn,
	author = {Snowden-Ifft, D. P. and Freeman, E. S. and Price, P. B.},
	title = {{Limits on dark matter using ancient mica}},
	doi = {10.1103/PhysRevLett.74.4133},
	journal = {Phys. Rev. Lett.},
	volume = {74},
	pages = {4133--4136},
	year = {1995}
}

@article{Soppera:2014zsj,
	author = {Soppera, N. and Bossant, M. and Dupont, E.},
	title = {{JANIS 4: An Improved Version of the NEA Java-based Nuclear Data Information System}},
	doi = {10.1016/j.nds.2014.07.071},
	journal = {Nucl. Data Sheets},
	volume = {120},
	pages = {294--296},
	year = {2014}
}

@inproceedings{Sublet2016TENDL,
	author = {Sublet, J. Ch. and Koning, A. J. and Rochman, D. and Fleming, M. and Gilbert, M.},
	title = {{TENDL-2015}: Delivering Both Completeness and Robustness},
	booktitle = {Advances in Nuclear Nonproliferation Technology and Policy Conference},
	address = {Santa Fe, NM, USA},
	year = {2016}
}

@article{Theodosopoulos:2026ehn,
	author = {Theodosopoulos, Dionysios P. and Freese, Katherine and Kelso, Chris and Stengel, Patrick},
	title = {{Projected sensitivity of paleodetectors to dark matter effective interactions with nuclei}},
	eprint = {2603.13629},
	archiveprefix = {arXiv},
	primaryclass = {astro-ph.CO},
	doi = {10.1103/gnbr-ck58},
	journal = {Phys. Rev. D},
	volume = {113},
	number = {12},
	pages = {123044},
	year = {2026}
}

@techreport{Wilson:SOURCES4A,
	author = {Wilson, W. B. and Perry, R. T. and Charlton, W. S. and Parish, T. A. and Estes, G. P. and Brown, T. H. and Arthur, E. D. and Bozoian, M. and England, T. R. and Madland, D. G. and Stewart, J. E.},
	title = {{SOURCES 4A: A Code for Calculating ($\alpha$,n), Spontaneous Fission, and Delayed Neutron Sources and Spectra}},
	institution = {Los Alamos National Laboratory},
	number = {LA-13639-MS},
	doi = {10.2172/15215},
	month = {9},
	year = {1999}
}

@article{XENON:2018voc,
	author = {Aprile, E. and others},
	collaboration = {XENON},
	title = {{Dark Matter Search Results from a One Ton-Year Exposure of XENON1T}},
	eprint = {1805.12562},
	archiveprefix = {arXiv},
	primaryclass = {astro-ph.CO},
	doi = {10.1103/PhysRevLett.121.111302},
	journal = {Phys. Rev. Lett.},
	volume = {121},
	number = {11},
	pages = {111302},
	year = {2018}
}

@article{XENON:2019zpr,
	author = {Aprile, E. and others},
	collaboration = {XENON},
	title = {{Search for Light Dark Matter Interactions Enhanced by the Migdal Effect or Bremsstrahlung in XENON1T}},
	eprint = {1907.12771},
	archiveprefix = {arXiv},
	primaryclass = {hep-ex},
	doi = {10.1103/PhysRevLett.123.241803},
	journal = {Phys. Rev. Lett.},
	volume = {123},
	number = {24},
	pages = {241803},
	year = {2019}
}

@article{XENON:2023cxc,
	author = {Aprile, E. and others},
	collaboration = {XENON},
	title = {{First Dark Matter Search with Nuclear Recoils from the XENONnT Experiment}},
	eprint = {2303.14729},
	archiveprefix = {arXiv},
	primaryclass = {hep-ex},
	doi = {10.1103/PhysRevLett.131.041003},
	journal = {Phys. Rev. Lett.},
	volume = {131},
	number = {4},
	pages = {041003},
	year = {2023}
}

@article{XENON:2024hup,
	author = {Aprile, E. and others},
	collaboration = {XENON},
	title = {{First Search for Light Dark Matter in the Neutrino Fog with XENONnT}},
	eprint = {2409.17868},
	archiveprefix = {arXiv},
	primaryclass = {hep-ex},
	doi = {10.1103/PhysRevLett.134.111802},
	journal = {Phys. Rev. Lett.},
	volume = {134},
	number = {11},
	pages = {111802},
	year = {2025}
}

@article{XENON:2025vwd,
	author = {Aprile, E. and others},
	collaboration = {XENON},
	title = {{WIMP Dark Matter Search Using a 3.1 Tonne-Year Exposure of the XENONnT Experiment}},
	eprint = {2502.18005},
	archiveprefix = {arXiv},
	primaryclass = {hep-ex},
	doi = {10.1103/msw4-t342},
	journal = {Phys. Rev. Lett.},
	volume = {135},
	number = {22},
	pages = {221003},
	year = {2025}
}

@article{Zhang:2022ijx,
	author = {Zhang, Yu and Song, Mao and Chen, Liangwen},
	title = {{Dark states with electromagnetic form factors at electron colliders}},
	eprint = {2208.08142},
	archiveprefix = {arXiv},
	primaryclass = {hep-ph},
	doi = {10.1103/PhysRevD.107.055023},
	journal = {Phys. Rev. D},
	volume = {107},
	number = {5},
	pages = {055023},
	year = {2023}
}

@article{Ziegler:2010bzy,
	author = {Ziegler, James F. and Ziegler, M. D. and Biersack, J. P.},
	title = {{SRIM {\textendash} The stopping and range of ions in matter (2010)}},
	doi = {10.1016/j.nimb.2010.02.091},
	journal = {Nucl. Instrum. Meth. B},
	volume = {268},
	pages = {1818--1823},
	year = {2010}
}

\end{document}